\pdfoutput=1
\documentclass[journal]{IEEEtran}

\usepackage{amsmath,amssymb,amsthm,mathtools}
\usepackage{graphicx}
\usepackage{cite}
\usepackage{booktabs}
\usepackage{xcolor}
\usepackage{tikz}
\usetikzlibrary{arrows.meta,positioning,calc,fit}
\usepackage[hidelinks]{hyperref}
\hypersetup{pdftitle={Hold-Up and Freshness-for-Access Contracts for Selfish Age-of-Information Relaying},
  pdfauthor={John Tadrous}}

\newtheorem{theorem}{Theorem}
\newtheorem{proposition}{Proposition}
\newtheorem{lemma}{Lemma}
\newtheorem{corollary}{Corollary}
\newtheorem{assumption}{Assumption}
\newtheorem{definition}{Definition}
\theoremstyle{remark}
\newtheorem{remark}{Remark}
\DeclareMathOperator{\spr}{spr}
\DeclareMathOperator*{\argmin}{arg\,min}

\newcommand{\ns}{\mathrm{s}}
\newcommand{\nd}{\mathrm{d}}
\newcommand{\SO}{\mathrm{SO}}
\newcommand{\own}{\mathrm{own}}
\newcommand{\fwd}{\mathrm{fwd}}
\newcommand{\cM}{\mathcal M}
\newcommand{\cX}{\mathcal X}
\newcommand{\cZ}{\mathcal Z}
\newcommand{\cA}{\mathcal A}

\newcommand{\vx}{\mathbf x}
\newcommand{\vy}{\mathbf y}
\newcommand{\vz}{\mathbf z}
\newcommand{\vm}{\mathbf m}
\newcommand{\vone}{\mathbf 1}
\newcommand{\bPhi}{\boldsymbol\Phi}
\newcommand{\bnu}{\boldsymbol\nu}
\newcommand{\bmu}{\boldsymbol\mu}
\newcommand{\Bs}{\mathsf B_{\ns}}
\newcommand{\Br}{\mathsf B_{j}}
\newcommand{\Bc}{\mathsf C_{j}}
\newcommand{\hJ}{\widehat J}

\newcommand{\NvalMed}{0.06}
\newcommand{\NvalMax}{0.39}
\newcommand{\NvalN}{42}
\newcommand{\NvalIn}{41}
\newcommand{\NvalPol}{18}
\newcommand{\NwitU}{0.1573}
\newcommand{\NwitClow}{0.5358}
\newcommand{\NwitMargin}{0.08}
\newcommand{\NvpN}{24}
\newcommand{\NsplCondR}{1.3}
\newcommand{\NsplCondS}{2.8}
\newcommand{\NvpcSo}{1.599}
\newcommand{\NvpcFw}{1.498}
\newcommand{\NvpcGain}{6.3}
\newcommand{\NvpcPhi}{0.12}
\newcommand{\NvpcAf}{0.92}
\newcommand{\NvpcMcSo}{1.599}
\newcommand{\NvpcMcFw}{1.498}
\newcommand{\NflCert}{3.7}
\newcommand{\NfixAlo}{4.4}
\newcommand{\NfixAhi}{4.8}
\newcommand{\NfixBlo}{11.5}
\newcommand{\NfixBhi}{12.3}
\newcommand{\NsoSplMax}{0.42}
\newcommand{\NregF}{0.48}
\newcommand{\NprivFF}{0.36}
\newcommand{\NprivFFlo}{0.32}
\newcommand{\NprivFFhi}{0.58}
\newcommand{\NprivOwn}{0.92}
\newcommand{\NprivJsA}{110}
\newcommand{\NprivJsB}{1.55}
\newcommand{\NselA}{0.28}
\newcommand{\NselB}{0.32}
\newcommand{\NsensGainMin}{8}
\newcommand{\NsensGainMax}{17}
\newcommand{\NsensN}{15}
\newcommand{\NfsBest}{0.65}
\newcommand{\NfsGrid}{0.6}
\newcommand{\NfsGain}{0.1}
\newcommand{\NobR}{50.4}
\newcommand{\NobMu}{0.62}
\newcommand{\NobJs}{105.8}
\newcommand{\NobJr}{113.9}
\newcommand{\NobRlow}{43}
\newcommand{\NobRhigh}{50}
\newcommand{\NwinSMsix}{4}
\newcommand{\NwinRMsix}{4}
\newcommand{\NwinSZero}{26}
\newcommand{\NwinRZero}{19}
\newcommand{\NwinSSix}{66}
\newcommand{\NwinRSix}{52}
\newcommand{\NwinSBlk}{100}
\newcommand{\NwinRBlk}{88}
\newcommand{\NsoVrBlk}{0.970}
\newcommand{\NhuJrMin}{96.8}
\newcommand{\NhuMuMin}{0.92}
\newcommand{\NhuPhiMin}{0.005}
\newcommand{\NhuJsMin}{2.44}
\newcommand{\NhuBestOne}{0.25}
\newcommand{\NhuBestThree}{0.12}
\newcommand{\NhuL}{96.6}
\newcommand{\NhuGain}{15}
\newcommand{\NhuCbar}{0.97}
\newcommand{\NhuRo}{45.5}
\newcommand{\NonDsel}{1.16}
\newcommand{\NonDBsel}{-1.5}
\newcommand{\NonWsel}{2}
\newcommand{\NonDthr}{1.17}
\newcommand{\NonDBthr}{-1.25}
\newcommand{\NonPhiThr}{0.7}
\newcommand{\NonMuThr}{0.62}
\newcommand{\NonMuObThr}{0.60}
\newcommand{\NonGainThr}{0.1}
\newcommand{\NonWthr}{5}
\newcommand{\NonDzero}{1.29}
\newcommand{\NonWzero}{19}
\newcommand{\NgameStatus}{converged}
\newcommand{\NgameWorseFrom}{1}
\newcommand{\NgPhiZero}{0.35}
\newcommand{\NgWorseThree}{12}
\newcommand{\NgPhiSix}{0.05}
\newcommand{\NgWorseSix}{20}
\newcommand{\NgRatioSix}{3.5}
\newcommand{\NgWSixPct}{157}
\newcommand{\NcmpN}{16}
\newcommand{\NcmpCycles}{4}
\newcommand{\NcmpSymGap}{2.2}
\newcommand{\NcmpWhMuFull}{0.35}
\newcommand{\NcmpWhMuNone}{0.18}
\newcommand{\NcmpWhJrPct}{17}
\newcommand{\NcmpSymD}{1.07}
\newcommand{\NcmpDfullMax}{1.26}
\newcommand{\NcmpDthrMin}{1.32}
\newcommand{\NcmpWmax}{3.6}
\newcommand{\NfineShirk}{11}
\newcommand{\NfineAfMax}{0.5}
\newcommand{\NhybBR}{5}
\newcommand{\NhybCtr}{11}
\newcommand{\NhybMax}{5.5}
\newcommand{\NhybDlo}{1.26}
\newcommand{\NhybDhi}{1.32}
\newcommand{\NgsGrid}{2304}
\newcommand{\NncPct}{12}
\newcommand{\NvthMed}{0.07}
\newcommand{\NvthN}{24}
\newcommand{\NvthIn}{24}
\newcommand{\NvthPol}{6}
\newcommand{\NvsmN}{16}
\newcommand{\NmvN}{12}
\newcommand{\NmvJsOne}{105.8}
\newcommand{\NmvGsOne}{26}
\newcommand{\NmvGrOne}{19}
\newcommand{\NmvJsTwo}{104.9}
\newcommand{\NmvGsTwo}{30}
\newcommand{\NmvGrTwo}{25}
\newcommand{\NmvJsThree}{105.3}
\newcommand{\NmvGsThree}{32}
\newcommand{\NmvGrThree}{28}
\newcommand{\NmmFqThreeD}{1.28}
\newcommand{\NmmSixTwoD}{1.55}
\newcommand{\NmmSixThreeD}{1.40}
\newcommand{\NmmTdOne}{69.4}
\newcommand{\NmmTdTwo}{2.2}
\newcommand{\NmmTdThree}{2.9}

\begin{document}

\title{Hold-Up and Freshness-for-Access Contracts\\ for Selfish Age-of-Information Relaying}

\author{John~Tadrous%
\thanks{This work has been submitted to the IEEE for possible publication. Copyright may be transferred
without notice, after which this version may no longer be accessible.}%
\thanks{J. Tadrous is with the Department of Electrical and Computer Engineering, Gonzaga
University, Spokane, WA 99258 USA (e-mail: tadrous@gonzaga.edu).}}

\maketitle

\begin{abstract}
A sensing relay that minimizes its own age of information (AoI) forwards a source's updates only
when it pays. A natural payment-free incentive is a sink minimizing network AoI given the policies.
Such a sink compensates weak relaying with more polling, which a relay the source depends on exploits by
throttling (hold-up). With Rayleigh fading and a blocked direct link, we prove that as forwarding
vanishes, the sink polls the relay as much as allowed while the source's AoI diverges, and test the
relay's gain by comparing a closed-form AoI with the optimum's. Numerically, hold-up starts at moderate indispensability and can
leave the source worse off than no relay. A forwarding rival bounds the source's AoI; in computations
with two and three relays, throttling returns abruptly as rivals weaken. We propose freshness-for-access
contracts: the sink commits to an allocation while the nodes' AoIs meet targets. For any number of
relays, targets equal to the network optimum's AoIs make that optimum an equilibrium whenever every node
prefers it to source-only operation; numerically, contracts pay off only where some relay is
indispensable. All AoIs are computed exactly.
\end{abstract}


\section{Introduction}
\label{sec:intro}

\IEEEPARstart{A}{ge} of information (AoI) measures how fresh a monitor's knowledge of a
remote process is: the time elapsed since the newest delivered update was generated
\cite{kaul2012realtime,aoi_survey}. In sensing teams such as mobile robots, UAV swarms, or
distributed environmental monitors, every node tracks a process of its own and reports it to a
common sink over a shared wireless channel. When one node's link to the sink is weak, a
neighbor that overhears it can rescue its updates by forwarding them. Relaying for freshness is
well studied \cite{gu2021twohop,pan2023relay,wprcn2021aoi,vaezi2023aloha,tripathi2023multihop},
for obedient relays.

A sensing relay is not obedient by default. Forwarding someone else's packet costs it a
transmission opportunity that could have carried its own update, and the transmit power it
needs is power taken from its own sensing. A relay that minimizes the AoI of its own process
has no reason to forward unless forwarding pays. The question is how a sink can make it pay
without money: with the one currency every sink controls, access to the channel.

\emph{The natural answer, and why it fails.} A sink that minimizes network AoI given the nodes'
policies, a \emph{best-response sink}, seems to reward a useful relay: once its forwards carry the source's freshness, polling it becomes valuable, and the
extra polls also carry its own updates. But the same logic rewards it for forwarding \emph{less}: when rescues become rare, the source's AoI grows, and a
network-optimal sink must poll the relay even more to keep the source alive. A selfish relay on
which the source depends throttles forwarding, keeps the source on life support, and collects the
polling. We call this \emph{hold-up}, after the contract-theory problem in which, without a binding contract, a
party exploits another's dependence on it \cite{hart1988incomplete}: a single relay is a monopolist whose only
competitor is the direct link, and it restricts supply to raise its price. Hold-up needs no failing link,
but it does need market power: with several relays, the sink can answer a throttling relay by polling a
rival that also overhears the source, so withholding loses access instead of buying it.

\emph{Our answer.} The sink should commit to a \emph{freshness target} rather than to a best
response. In a \emph{freshness-for-access contract}, the sink operates at a cooperative
allocation as long as the nodes' AoIs stay at or below their targets, and falls back to
source-only operation otherwise. The AoIs depend only on decoded timestamps, which the sink
observes. It cannot be exploited by throttling, because the allocation no longer rises when
forwarding falls. Targets equal to the AoIs of the network-optimal design make
it an equilibrium whenever every node prefers it to source-only operation, by a one-line optimality argument that needs
no fixed-point theorem.

\emph{The wireless side.} The model keeps the physical layer explicit: the sink's rate sets every link's
decoding threshold and the slot length, with an interior optimum, and a transmitting node divides
its power between sensing and the radio.

\subsection*{Contributions}
\begin{enumerate}
\item \emph{Exact analysis} (Section~\ref{sec:analysis}, any $M$). For one source, $M$ sensing relays,
and random polling, every node's AoI is the solution of a finite linear system. There is no age
truncation, and an evaluation takes milliseconds. The key is that the source packets held in buffers
and caches are always ordered by age. A closed-form condition says when the smallest sensing power share is optimal in source-only operation.
\item \emph{Hold-up under monopoly} (Section~\ref{sec:holdup}, $M=1$). We define
indispensability and hold-up. With a blocked direct link, vanishing forwarding earns a single relay
maximal polling from the best-response sink while the source's AoI diverges, and comparing one closed-form
AoI with the optimum's certifies the relay's gain; under a margin condition, throttling becomes extreme as the link weakens.
Computations show hold-up from moderate indispensability on.
\item \emph{Freshness-for-access contracts} (Section~\ref{sec:contract}, $M=1$). An implementation
theorem: with targets equal to the optimum's AoIs, the network-optimal policies form an equilibrium, by
construction, whenever no node would do better under source-only operation; as the direct link weakens,
this participation condition holds with a margin given in closed form.
\item \emph{When contracts are needed} (Section~\ref{sec:multi}, $M\ge2$). For any $M$, a forwarding
rival keeps the source's AoI bounded and, if the sink's response is unique, gives each relay a best
response; with two and three relays, throttling returns once one relay's indispensability passes a
threshold, and each added rival lowers that indispensability.
Targets on every node implement the optimum for any $M$. Contracts are needed where some relay is
indispensable, which the sink can test.
\end{enumerate}

Section~\ref{sec:numerical} reports numerical results,
and Section~\ref{sec:conclusion} concludes. Proofs are in the appendices.

\section{Related Work}
\label{sec:related}

\emph{AoI with relays.} Gu \emph{et al.}\ optimize a two-hop status-update system under a
resource constraint \cite{gu2021twohop}. Pan \emph{et al.}\ compare relay-assisted and direct
schemes and show that relaying helps only when the direct link is weak \cite{pan2023relay}.
Zheng \emph{et al.}\ analyze wireless-powered relays \cite{wprcn2021aoi}, and Tripathi
\emph{et al.}\ study freshness in multihop networks \cite{tripathi2023multihop}. Closest to our
analysis, Vaezi \emph{et al.}\ model a slotted-ALOHA network in which a relay with its own process
probabilistically accepts and relays a source's packets, and they derive exact AoI distributions
for both nodes \cite{vaezi2023aloha}. All of these treat the relay's forwarding behavior as a
design choice, not as the choice of a self-interested node. Our sink's polling is a stationary
randomized instance of AoI-optimal scheduling \cite{kadota2018scheduling,talak2020optimizing}.

\emph{Strategic AoI and incentives for relaying.} Chiariotti and Badia model strategic
AoI-aware interaction over a relay channel \cite{chiariotti2024strategic}. Badia and Munari
study AoI games in random access \cite{badia2021game}, and Catania \emph{et al.}\ study static
and repeated cooperative games for AoI \cite{catania2025cooperative}. For throughput, Canzian
\emph{et al.}\ promote relaying through Stackelberg dynamic scheduling, in which the base station
rewards relays with access \cite{canzian2013stackelberg}. Contract theory has been used to
incentivize cooperation \cite{liu2014contract}. AoI-aware incentives exist for
crowdsensing \cite{xiao2023crowdsensing} and for a selfish auxiliary node in wireless-powered
relay networks \cite{luan2021entropy}. Zhang \emph{et al.}\ design prices for fresh data that a source sells
to a destination \cite{zhang2021pricing}, and Hao and Duan regulate platforms that compete for freshness
over a shared network \cite{hao2020regulating}. Neither involves a forwarder; here the incentive is
channel access, and a relay controls a third party's freshness.

\emph{Gap.} To our knowledge, no prior work (i) models a relay with its own AoI objective,
timestamp-preserving rescues, and hidden buffers; (ii) shows that the network-AoI-optimal allocation
is exploitable by throttling and, in our computations, governed by market power; or (iii) designs a freshness-target contract
that provably implements the network optimum, with exact AoI evaluation.

\section{System Model}
\label{sec:model}

The model and the analysis of Section~\ref{sec:analysis} hold for any number $M$ of relays; each
later section states whether it specializes to $M=1$.

\subsection{Nodes, Links, and Polling}
\label{sec:links}
A source $\ns$ and $M\ge1$ sensing relays $\mathrm r_1,\dots,\mathrm r_M$ each monitor a
distinct physical process and report to a sink $\nd$. Every relay can overhear the source.
Time is slotted. The sink selects a transmission rate $R\in[R_{\min},R_{\max}]$, $R_{\min}>0$,
so an $L$-bit packet occupies a slot of duration $T(R)=L/R$ seconds. Slot $k$ starts at
$t_k=kT(R)$. In each slot the sink polls exactly one node: the source with probability
$\mu_{\ns}$ and relay $j$ with probability $\mu_j$, independently across slots. The
allocation is $\vz=(R,\boldsymbol\mu)$, $\boldsymbol\mu=(\mu_\ns,\mu_1,\dots,\mu_M)$, in
\[
\cZ\triangleq[R_{\min},R_{\max}]\times\Big\{\boldsymbol\mu:\ \mu_\ns+\textstyle\sum_j\mu_j=1,\
\mu_\ns,\mu_j\ge\epsilon_\mu\Big\},
\]
with $\epsilon_\mu>0$ a minimum polling share.

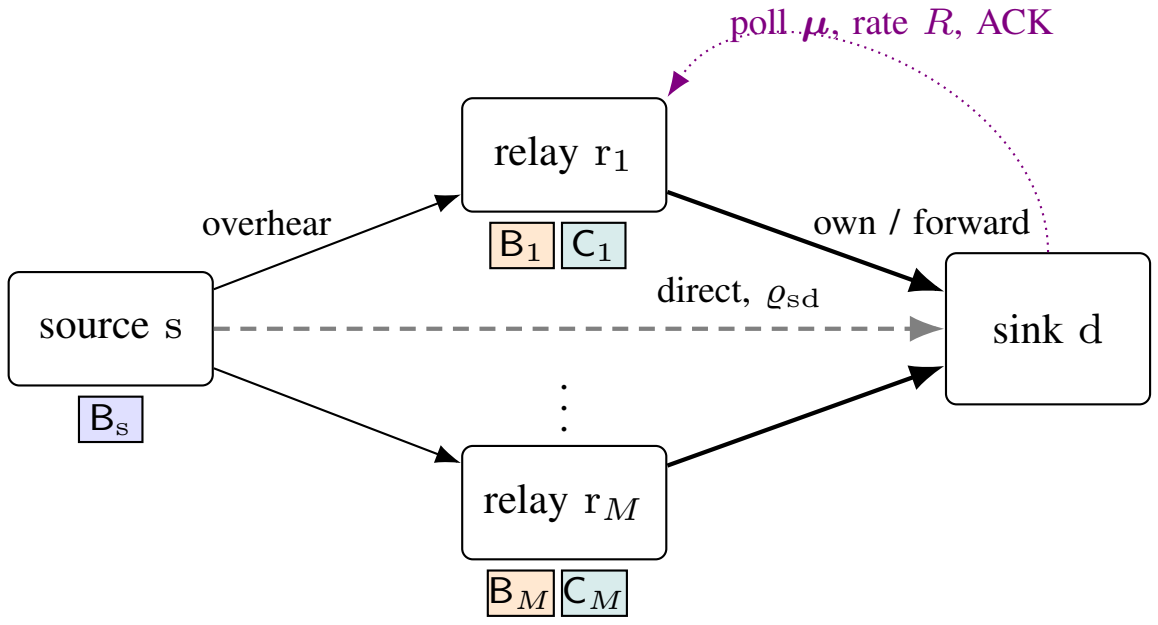
\begin{figure}[!t]
\centering
\begin{tikzpicture}[font=\footnotesize, >=Latex,
  node/.style={draw, rounded corners=2pt, minimum width=1.35cm, minimum height=0.75cm, align=center, fill=white},
  buf/.style={draw, minimum width=0.42cm, minimum height=0.30cm, inner sep=0pt, font=\scriptsize}]
\node[node] (s) at (0,0) {source $\ns$};
\node[buf, below=0.06cm of s, fill=blue!12] (bs) {$\Bs$};
\node[node] (r1) at (3.0,1.15) {relay $\mathrm r_1$};
\node[buf, below left=0.06cm and -0.62cm of r1, fill=orange!18] (b1) {$\mathsf B_1$};
\node[buf, right=0.04cm of b1, fill=teal!15] (c1) {$\mathsf C_1$};
\node[node] (rM) at (3.0,-1.15) {relay $\mathrm r_M$};
\node[buf, below left=0.06cm and -0.62cm of rM, fill=orange!18] (bM) {$\mathsf B_M$};
\node[buf, right=0.04cm of bM, fill=teal!15] (cM) {$\mathsf C_M$};
\node at (3.0,-0.42) {$\vdots$};
\node[node, minimum height=1.0cm] (d) at (6.2,0) {sink $\nd$};
\draw[->, thick, densely dashed, gray] (s) -- node[above, pos=0.72, font=\scriptsize, text=black]{direct, $\varrho_{\ns\nd}$} (d);
\draw[->] (s) -- node[above left, font=\scriptsize, inner sep=1pt]{overhear} (r1);
\draw[->] (s) -- (rM);
\draw[->, thick] (r1) -- node[above right, font=\scriptsize, inner sep=1pt]{own / forward} (d);
\draw[->, thick] (rM) -- (d);
\draw[->, violet, densely dotted] (d.north) .. controls +(0,1.1) and +(0.6,0.9) .. node[above, font=\scriptsize, text=violet]{poll $\bmu$, rate $R$, ACK} (r1.north east);
\end{tikzpicture}
\caption{One source and $M$ sensing relays report to a polling sink. Each relay has an own buffer
$\mathsf B_j$ and a cache $\mathsf C_j$ for overheard source packets.}
\label{fig:model}
\end{figure}

\emph{Channels.} Links are subject to independent block Rayleigh fading that is constant
within a slot and independent across slots and links. A transmission by node $i$ with power
$P$ to receiver $\ell$ has received SNR $\Gamma=P\beta_{i\ell}G/(N_0B)$, where $\beta_{i\ell}$ is the mean
path gain (path loss and shadowing), $G\sim\mathrm{Exp}(1)$, $N_0$ is the noise power spectral density,
and $B$ is the bandwidth. Decoding at rate $R$ succeeds iff $\Gamma\ge\theta(R)\triangleq2^{R/B}-1$. A node with power
budget $P_i$ that spends a fraction $1-\alpha$ on transmission therefore succeeds with
probability
\begin{equation}
\bar p_{i\ell}(\alpha,R)=\exp\!\Big[-\frac{\theta(R)\,\varrho_{i\ell}}{1-\alpha}\Big],\qquad
\varrho_{i\ell}\triangleq\frac{N_0B}{\beta_{i\ell}P_i},
\label{eq:pbar}
\end{equation}
where $\varrho_{i\ell}$ is the \emph{severity} of link $(i,\ell)$. It grows with distance and
shadowing. We also allow $\varrho_{\ns\nd}=\infty$, so that $\bar p_{\ns\nd}\equiv0$: the direct link is
then \emph{blocked}, for instance by an obstacle. We call the direct link \emph{weak} in the regime
$\varrho_{\ns\nd}\to\infty$; a superscript $\infty$ marks blocked-link quantities, as in $W^\infty$ and $J_i^\infty$. A source transmission is received by the sink and by every relay; the
$M+1$ decoding outcomes are independent.

\subsection{Sensing and the Slot Timeline}
\label{sec:timeline}
Each node divides its power between sensing and transmission. A node that transmits in a
slot spends a fraction $\alpha\in\cA\triangleq[\epsilon_\alpha,1-\epsilon_\alpha]$ of its power on sensing, its
\emph{sensing power share} (or \emph{split}): power $\alpha P_i$ for sensing and $(1-\alpha)P_i$ for
transmission. A larger $\alpha$ thus means more sensing and less transmit power; the floor $\epsilon_\alpha$ is
the smallest sensing power share and gives the largest transmit power. A node that does not transmit (unpolled, or
polled but silent) senses with full power, $\alpha=1$. A sensing attempt in a slot yields a
valid sample with probability
\begin{equation}
g_i(\alpha,R)=1-\exp[-\lambda_i(\alpha)T(R)],
\label{eq:gen}
\end{equation}
where $\lambda_i(\cdot)>0$ is continuously differentiable and increasing. Given the mode and the actions
(defined below), acquisition outcomes are independent across nodes, independent of all
decoding outcomes, and independent across slots.

The order of events within slot $k$ is:
\begin{enumerate}
\item The sink draws the poll. The polled node chooses its action from its
\emph{beginning-of-slot} buffers, and every node fixes its power split for the slot.
\item A transmitting node sends a sample it held at the start of the slot: its own buffered
sample, or a cached source packet.
\item Throughout the slot every node senses with its sensing share and acquires a sample with
probability~\eqref{eq:gen}. The sample is timestamped $t_k$ and, at the end of the slot,
replaces the node's own buffered sample, if any.
\item The sink broadcasts an acknowledgment (ACK) carrying the origin and the timestamp of
any packet it decoded in the slot.
\end{enumerate}
Sensing and transmission thus run in parallel, and a sample is first transmittable in the slot
after its acquisition. In particular, (a) a polled source whose buffer is empty at the start of the slot is silent and senses at
full power, and a polled relay whose own buffer is empty forwards or is silent; and (b) a transmitting node senses with share $\alpha$ and
buffers what it acquires for a later slot, whether or not its transmission succeeds. Stamping
the sample with the slot's start $t_k$ overstates its age by less than a slot.

\subsection{Buffers and Relay Actions}
The source has a one-sample buffer $\Bs$. Relay $j$ has a one-sample own buffer $\Br$ and a
one-packet cache $\Bc$ for overheard source packets. A newer sample of a stream replaces an
older one. When a source transmission fails at the sink but relay $j$ decodes it, the packet
enters $\Bc$ if it is newer than the cached one. When the ACK announces a source packet, every
buffered or cached source packet with the same or an earlier timestamp is discarded,
because it can no longer improve the sink's freshness.

Relay $j$'s state is $s_1$ (both $\Br,\Bc$ empty), $s_2$ (only $\Br$ full), $s_3$ (only $\Bc$
full), or $s_4$ (both full). Its stationary policy is
\[
\vx_j=\big(\alpha^{\own}_j,\ \alpha^{\fwd}_{j,3},\ \alpha^{\fwd}_{j,4},\ \varphi_{j,3},\ \varphi_{j,4}\big)\in
\cX_j\triangleq\cA^3\times[0,1]^2 .
\]
When polled in $s_2$ it sends its own sample with split $\alpha^{\own}_j$. In $s_3$ it
forwards the cached packet with probability $\varphi_{j,3}$ (split $\alpha^{\fwd}_{j,3}$) and
otherwise is silent, sensing at full power. In $s_4$ it forwards with probability $\varphi_{j,4}$ (split
$\alpha^{\fwd}_{j,4}$) and otherwise sends its own sample (split $\alpha^\own_j$). In $s_1$ it is
silent. A forwarded (``rescued'') packet keeps its timestamp. A polled source with
a nonempty buffer transmits with split $\alpha_\ns\in\cX_\ns\triangleq\cA$. The policy
profile is $\vx=(\alpha_\ns,\vx_1,\dots,\vx_M)\in\cX=\cX_\ns\times\prod_j\cX_j$; a relay with
$\varphi_{j,3}=\varphi_{j,4}=0$ is \emph{non-forwarding}.

\emph{Decoding.} Each transmission is decoded, or not, on its own: neither the sink nor a relay
combines it with earlier failed copies. A polled source that has not acquired a newer sample resends
its buffered one.

\subsection{Freshness Metrics and Objectives}
Let $U_i(k)$ be the generation time of the newest sample of process $i\in\{\ns,1,\dots,M\}$
delivered by the start of slot $k$. Let $\Delta_i(k)=t_k-U_i(k)$ and
$\delta_i(k)=\Delta_i(k)/T(R)$. Deliveries take effect at slot ends and the age grows
linearly within a slot, so the long-run average AoI is
\begin{equation}
J_i(\vz,\vx)=T(R)\Big[\limsup_{N\to\infty}\frac1N\sum_{k=0}^{N-1}\mathbb E[\delta_i(k)]+\frac12\Big].
\label{eq:aoi}
\end{equation}
The source's AoI counts direct and rescued deliveries with their original timestamps. Each
node minimizes its own AoI: the source chooses $\alpha_\ns$ to minimize $J_\ns$, and relay $j$
chooses $\vx_j$ to minimize $J_j$. The sink's cost is the weighted network AoI
\begin{equation}
W(\vz,\vx)=w_\ns J_\ns(\vz,\vx)+\textstyle\sum_{j=1}^Mw_jJ_j(\vz,\vx),\qquad w_\ns,w_j>0.
\label{eq:W}
\end{equation}

\emph{Information.} The sink observes which node it polled, the origin and timestamp of each
decoded packet, and therefore the AoI of every process and, for each relay, the number and
freshness of the source packets it delivered. It does not observe buffers or power splits. Every
allocation rule here uses only these observations; the best-response rule of Section~\ref{sec:holdup} also needs
the network AoI at allocations not in use, which the sink can measure by trying them.

\emph{Allocation rules and equilibrium.} The sink commits to an \emph{allocation rule} that
maps these observable long-run statistics to an allocation in $\cZ$. The nodes then choose
stationary policies simultaneously. A profile $\vx$ is an equilibrium if
no node can lower its own AoI by a unilateral change of policy, with the allocation
recomputed by the rule. Section~\ref{sec:holdup} studies the \emph{best-response rule}
$\vz^\star(\vx)\in\argmin_{\vz\in\cZ}W(\vz,\vx)$; Section~\ref{sec:contract} studies
freshness-for-access contracts.

\emph{Benchmarks.} The \emph{source-only} (SO) benchmark sets every relay to
non-forwarding and lets the sink choose $\vz$ to minimize $W$. Its per-node values are
$(V_\ns^\SO,V_1^\SO,\dots,V_M^\SO)$. An \emph{obedient optimum} $(\vz^\dagger,\vx^\dagger)\in\argmin_{\cZ\times\cX}W$ is
the network-optimal design for nodes that follow the sink's prescribed policies, ignoring incentives.
We write $W^\dagger=W(\vz^\dagger,\vx^\dagger)$, $J^\dagger_i=J_i(\vz^\dagger,\vx^\dagger)$, and $\mu^\dagger_j$,
$\alpha^\dagger_\ns$, $\varphi^\dagger_{j,3}$, and so on, for its components. With $\varrho_{\ns\nd}<\infty$ a
minimizer exists, because $\cZ\times\cX$ is compact and $W$ is continuous on it
(Theorem~\ref{thm:exact}(e)). With a blocked link we assume that one exists with
$\varphi^\dagger_{j,3}>0$ for some $j$. Minimizers need not be unique; results stated for an obedient
optimum hold for each of them.

\section{Exact AoI Analysis}
\label{sec:analysis}

\emph{Scope.} Everything in this section holds for any number $M$ of relays.

\subsection{Source-Only Operation}
With non-forwarding relays the streams decouple: each node is a single-buffer process
polled with probability $\xi$ ($\xi=\mu_\ns$ for the source, $\xi=\mu_j$ for relay $j$). Let
$a=g_i(1,R)$ and $b=g_i(\alpha,R)$ (acquisition when silent and when transmitting), $d=\xi\bar p_{i\nd}(\alpha,R)$
(delivery from a full buffer), $e=(1-b)d$ (a delivery that empties it), and
$c=(1-\xi)(1-a)+\xi(1-\bar p_{i\nd}(\alpha,R))(1-b)$ (a full buffer keeps its sample).

\begin{proposition}[Source-only AoI]
\label{prop:so}
If $a>0$ and $d>0$, the SO AoI of node $i$ that transmits with sensing power share $\alpha$ is
\begin{equation}
J_i^\SO(\xi,R,\alpha)=T(R)\Big[\frac12+\frac1a+\frac1d-\frac1{a+e}+\frac1{1-c}\Big].
\label{eq:so}
\end{equation}
\end{proposition}
\begin{proof}
Let $Q\in\{0,1\}$ be the buffer occupancy, $H$ the age (in slots) of the buffered sample, and
$A=\delta_i$, all at slot starts, with stationary $\pi_0=\Pr\{Q=0\}$ and $\pi_1=\Pr\{Q=1\}$. By the timeline in Section~\ref{sec:timeline}, a polled node
with a full buffer sends its buffered sample, and the buffer empties exactly when that sample is
decoded and no new sample was acquired in the slot (probability $e$). It fills from empty with
probability $a$. Hence $\pi_1=a/(a+e)=1-\pi_0$. A full buffer keeps its sample with
probability $c$, so $\bar H=\mathbb E[H\vone\{Q=1\}]$ satisfies $\bar H=\pi_1+c\bar H$, that is, $\bar H=\pi_1/(1-c)$. A delivery
(probability $d$ from a full buffer) sets $A$ to $H+1$. Balancing $\bar A_0=\mathbb E[A\vone\{Q=0\}]$ and $\bar A_1=\mathbb E[A\vone\{Q=1\}]$
over one slot gives
\begin{align*}
a\,\bar A_0&=(1-a)\pi_0+e\,(\bar H+\pi_1),\\
d\,\bar A_1&=a\,\bar A_0+a\,\pi_0+(d-e)(\bar H+\pi_1)+(1-d)\pi_1 .
\end{align*}
Substituting the first into the second gives $\bar A_1=1/d+\bar H$. Since $(1-a)\pi_0+e\pi_1=e/(a+e)$, the
first gives $\bar A_0=1/a-1/(a+e)+e\bar H/a$. Adding and using $\bar H=a/((a+e)(1-c))$ yields
$\bar A_0+\bar A_1=1/a+1/d-1/(a+e)+1/(1-c)$. Then \eqref{eq:aoi} gives~\eqref{eq:so}.
\end{proof}

Define $C_i(\xi,R)=\min_{\alpha\in\cA}J_i^\SO(\xi,R,\alpha)$. The SO benchmark solves
$\min_{\vz\in\cZ}\{w_\ns C_\ns(\mu_\ns,R)+\sum_jw_jC_j(\mu_j,R)\}$.

\subsection{Modes and Age Dynamics}
Call the source packets held at the start of a slot (in $\Bs$ or a cache) the \emph{live}
source packets, ordered from newest to oldest.

\begin{lemma}[Order structure]
\label{lem:order}
At every slot start: (i) if some cache is nonempty, then $\Bs$ is nonempty and holds the
newest live packet; (ii) every live packet is newer than the newest delivered source sample;
(iii) consequently every rescue strictly advances $U_\ns$, and a direct or rescued delivery
of a packet of age $h$ sets $\delta_\ns$ to $h+1$.
\end{lemma}
\begin{proof}
Caches only receive copies of transmitted $\Bs$ packets, and later acquisitions are newer.
$\Bs$ empties only through the ACK of its own packet or of a newer one, which also discards
every cached copy that is no newer (the timeline gives no other route). Any delivery
discards all live packets no newer than itself, which gives (ii), and (iii) follows.
\end{proof}

\begin{definition}[Mode]
The mode $\Theta_k$ records: whether $\Bs$ is full; for each relay, whether $\Br$ is full and which
live packet (by rank) $\Bc$ holds. The
continuous state is the vector $\vy_k$ that collects $\delta_\ns,\delta_1,\dots,\delta_M$, the
ages of the full own buffers, and the ages of the live source packets, all in slots. Its
dimension $q_m$ depends on the mode $m\in\cM$, the finite set of modes.
\end{definition}

For mode $m$ and slot outcome $\omega$ (poll, actions, acquisitions, and decoding outcomes), let $\Pr_m\{\omega\}$ be its probability and $F(m,\omega)$ the next mode. By
Lemma~\ref{lem:order} and the timeline, every component of the next continuous state is
either reset to one (a fresh sample) or equal
to one plus a component of $\vy_k$ (aging, or delivery of a buffered sample). Hence
\begin{equation}
\vy_{k+1}=\mathbf A_{m,\omega}\vy_k+\vone,\qquad \mathbf A_{m,\omega}\in\{0,1\}^{q_{F(m,\omega)}\times q_m},
\label{eq:affine}
\end{equation}
where each row of $\mathbf A_{m,\omega}$ has at most one nonzero entry. Let $\nu_m=\Pr\{\Theta=m\}$ and
$\vm_m=\mathbb E[\vy\,\vone\{\Theta=m\}]\in\mathbb R^{q_m}$ under the stationary law, stacked in $\vm$.

\subsection{Exact AoIs}

\begin{assumption}
\label{ass:reach}
All polling shares are positive, all acquisition probabilities are in $(0,1)$, and every
relay transmission selected with positive probability is decoded with positive probability. In
addition, either $\bar p_{\ns\nd}(\alpha_\ns,R)>0$ (the \emph{direct path}), or some relay $j$ has
$\bar p_{\ns j}(\alpha_\ns,R)>0$ and $\varphi_{j,3}>0$ (the \emph{relay path}).
\end{assumption}

\begin{theorem}[Exact finite-mode analysis]
\label{thm:exact}
(a) $(\Theta_k)$ is a finite Markov chain whose transitions do not depend on the ages.
(b) Under Assumption~\ref{ass:reach}, $(\Theta_k,\vy_k)$ has a unique stationary law with finite
first moments, $\bnu$ is the unique stationary distribution of $(\Theta_k)$, and $\vm$ uniquely
solves
\begin{equation}
(\mathbf I-\bPhi)\,\vm=\mathbf r,\qquad \spr(\bPhi)<1,
\label{eq:linear}
\end{equation}
where $\spr$ is the spectral radius, $\bPhi_{m'm}=\sum_{\omega:F(m,\omega)=m'}\Pr_m\{\omega\}\mathbf A_{m,\omega}$, and
$\mathbf r_{m'}=\vone\sum_m\nu_m\sum_{\omega:F(m,\omega)=m'}\Pr_m\{\omega\}$.
(c) The exact AoIs are
\begin{equation}
J_i=T(R)\Big(\frac12+\sum_{m\in\cM}\mathbf e_{i,m}^{\mathsf T}\vm_m\Big),\qquad i\in\{\ns,1,\dots,M\},
\label{eq:exactaoi}
\end{equation}
where $\mathbf e_{i,m}$ selects $\delta_i$ in mode $m$.
(d) The rescue rate of relay $j$ (rescues per slot) is
$n_j=\sum_m\nu_m\sum_{\omega\in\mathcal E_j(m)}\Pr_m\{\omega\}$, where $\mathcal E_j(m)$ is the set of outcomes in
which relay $j$'s forward is decoded.
(e) Fix one path of Assumption~\ref{ass:reach}. On every compact set of primitives on which its
probabilities are bounded away from zero, $\bnu$, $\vm$, $J_i$, and $n_j$ are continuous, and continuously differentiable in the
policy variables. For the relay path the set may include $\bar p_{\ns\nd}=0$: the AoIs are continuous as the
direct link weakens, up to a blocked link.
\end{theorem}

\begin{proof}See Appendix~\ref{app:exact}.\end{proof}

\begin{remark}[Consistency and complexity]
\label{rem:size}
With all relays non-forwarding, the modes decouple
and~\eqref{eq:exactaoi} reduces to~\eqref{eq:so}. The modes and the maps $\mathbf A_{m,\omega}$ are
enumerated once per structure (value of $M$, blocked or not). Each evaluation
then costs one $|\cM|$-state stationary solve and one sparse solve of size
$\sum_mq_m$. In our setting there are $8$, $48$ and $416$ modes
($28$, $272$ and $3{,}280$ unknowns) for one, two and three relays, and an evaluation takes $1$--$3$\,ms
for up to two relays and about $25$\,ms for three.
\end{remark}

\subsection{Power Splits}
\label{sec:splits}
A transmitting node's sensing power share trades decoding against sensing: raising $\alpha$ lowers
$\bar p_{i\nd}(\alpha,R)$ and raises $g_i(\alpha,R)$. Proposition~\ref{prop:split} resolves this trade-off in SO operation.

\begin{proposition}[Power splits]
\label{prop:split}
In SO operation, with the notation of Proposition~\ref{prop:so},
$p=\bar p_{i\nd}(\alpha,R)$,
\[
\frac{\partial J^\SO_i}{\partial\alpha}=T(R)\Big[\frac{\theta(R)\varrho_{i\nd}}{(1-\alpha)^2}\,p\,\Omega_p
-\frac{\partial g_i(\alpha,R)}{\partial\alpha}\,\Omega_b\Big],
\]
where $\Omega_p=\frac1{\xi p^2}+\xi(1-b)\big[\frac1{(1-c)^2}-\frac1{(a+e)^2}\big]\ge\frac1{\xi p^2}$ and
$\Omega_b=\frac{\xi p}{(a+e)^2}+\frac{\xi(1-p)}{(1-c)^2}$. Hence the floor $\epsilon_\alpha$ is an optimal sensing power share whenever, for every
$\alpha\in\cA$,
\begin{equation}
\theta(R)\varrho_{i\nd}\ge(1-\alpha)^2\,\frac{\partial g_i(\alpha,R)}{\partial\alpha}\Big[\frac1{(1-a)^2}
+\frac{\xi^2p}{((1-\xi)a+\xi p)^2}\Big],
\label{eq:floorpt}
\end{equation}
and in particular whenever
\begin{equation}
\theta(R)\varrho_{i\nd}\ge(1-\epsilon_\alpha)^2\,\bar g_i'\Big[\frac1{(1-a)^2}+\frac{\xi}{4(1-\xi)a}\Big],
\label{eq:floor}
\end{equation}
with $\bar g_i'=\max_{\alpha\in\cA}\partial g_i(\alpha,R)/\partial\alpha$.
\end{proposition}
\begin{proof}See Appendix~\ref{app:split}.\end{proof}

A larger sensing power share $\alpha$ erodes the link's margin $\theta(R)\varrho_{i\nd}$ and gains the sensing of one slot,
$\partial g_i/\partial\alpha\le\lambda_i'(\alpha)T(R)$; the rate decides which wins. Evaluated at the obedient optimum's
rate and polling, the SO condition \eqref{eq:floor} holds with a factor of at least $\NsplCondR$ (relay) and $\NsplCondS$
(source); at the low rates of source-only operation with a weak direct link, the relay's optimal sensing power share rises
(Section~\ref{sec:num1}).

\section{A Single Relay: Hold-Up Under Monopoly}
\label{sec:holdup}

\emph{Scope: $M=1$}, with $\mu=\mu_1=1-\mu_\ns$; we drop the relay's index from
its policy ($\varphi_3=\varphi_{1,3}$, etc.). Lemma~\ref{lem:renewal} holds for any $M$,
Remark~\ref{rem:monoM} extends the results to a monopoly among $M$ relays, and Section~\ref{sec:market}
adds rivals.

A \emph{best-response sink} minimizes network AoI but cannot commit, so it re-optimizes whenever the
policies change. It uses the \emph{best-response rule}
\begin{equation}
\vz^\star(\vx)\in\argmin_{\vz\in\cZ}W(\vz,\vx),
\label{eq:brrule}
\end{equation}
with an arbitrary tie-breaking selection, and the induced AoIs are $\hJ_i(\vx)=J_i(\vz^\star(\vx),\vx)$.
The rule pays for the source's freshness with polls. With one relay, the direct link is the sink's
only other way to reach the source: the relay is a monopolist, and it can restrict supply to raise
its price.

\subsection{Monopoly Power and Hold-Up}
\label{sec:defs}

\begin{definition}[Indispensability]
\label{def:indisp}
Fix all splits (our computations use $\epsilon_\alpha$, the obedient splits) and suppose the sink's responses
below are unique. The relay's \emph{indispensability} is
$D_1=\hJ_\ns(\vx_1^{\rm off})/\hJ_\ns(\vx_1^{\rm on})$, where $\vx_1^{\rm on}$ forwards in $s_3$ and sends
its own sample first in $s_4$ ($\varphi_3=1$, $\varphi_4=0$) and $\vx_1^{\rm off}$ does not forward.
\end{definition}

Here $D_1<\infty$ if and only if the direct link is not blocked (Section~\ref{sec:links}), and
$D_1\to\infty$ as it weakens: without forwarding the source is reached only directly, so the
numerator diverges by Lemma~\ref{lem:renewal} below, while the denominator stays bounded by
Theorem~\ref{thm:exact}(e). A blocked link is thus a monopoly without a substitute.

\begin{definition}[Hold-up]
\label{def:holdup}
Let $(\vz^\dagger,\vx^\dagger)$ be an obedient optimum, with the sink answering $\vx^\dagger$ by
$\vz^\dagger$. A relay policy $\vx_1$ that forwards less than $\vx^\dagger_1$ ($\varphi_3\le\varphi^\dagger_3$ and
$\varphi_4\le\varphi^\dagger_4$, not both equal) \emph{holds up} the sink if, with the source's split at $\alpha^\dagger_\ns$ and for
every selection, the relay is polled more and has a lower AoI: its share $\mu^\star$ in $\vz^\star(\vx)$ exceeds $\mu^\dagger$, and $\hJ_1<J^\dagger_1$.
\end{definition}

The sink then pays more for less, and the obedient optimum is not an equilibrium. A deviation
that gains no polls, such as sending the own sample first, is merely selfish.

\subsection{No Substitute: A Blocked Direct Link}
\label{sec:mech}
Consider the \emph{own-first} family $\vx(\varphi)=(\alpha_\ns,\alpha^\own,\alpha^\fwd_3,
\alpha^\fwd_4,\varphi,0)$: the relay sends its own sample whenever it has one, and forwards a
cached packet with probability $\varphi$ when it has nothing of its own. With a blocked link,
$\vx(\varphi)$ satisfies Assumption~\ref{ass:reach} for every $\varphi>0$. Small $\varphi$ means rare
rescues: the source's AoI grows and dominates $W$, and the sink's only lever on it is relay polling,
which also carries the relay's own updates.

\begin{lemma}[AoI and delivery rate]
\label{lem:renewal}
Under Assumption~\ref{ass:reach}, if node $i$'s updates are delivered at long-run rate $n_i$ per slot,
by any route, then $J_i\ge T(R)\,(2+1/(2n_i))$.
\end{lemma}

\begin{lemma}[Rare rescues]
\label{lem:rare}
Let the direct link be blocked and fix the splits. Define
\begin{equation}
\kappa(\vz)=\mu\,\pi_0(\mu,R)\,\bar p_{1\nd}(\alpha^\fwd_3,R),\qquad
\pi_0=\frac{e}{a+e},
\label{eq:kappa}
\end{equation}
with $a=g_1(1,R)$ and $e=[1-g_1(\alpha^\own,R)]\,\mu\,\bar p_{1\nd}(\alpha^\own,R)$, so that $\pi_0$ is the probability
that the relay's own buffer is empty under source-only operation (Proposition~\ref{prop:so}).
Then, uniformly on $\cZ$,
\begin{equation}
\begin{aligned}
&\lim_{\varphi\downarrow0}\varphi\,J_\ns(\vz,\vx(\varphi))=T(R)/\kappa(\vz),\\
&\lim_{\varphi\downarrow0}J_1(\vz,\vx(\varphi))=J_1^\SO(\mu,R,\alpha^\own).
\end{aligned}
\label{eq:rare}
\end{equation}
\end{lemma}

The first limit says that the relay's forwards are the source's only lifeline: they arrive at
rate $\varphi\kappa$, so the source's AoI is the mean time between them. The second says that the
relay's own process becomes a source-only process with polling $\mu$.

Let $\vz^\circ=(R^\circ,1-\epsilon_\mu)$ denote a minimizer of $T(R)/\kappa(\vz)$ over $\cZ$, the allocation
that keeps the source freshest when rescues are rare. Its polling is the cap because $\kappa$
increases in $\mu$ ($\pi_0$ does, through $e$). The rate $R^\circ$ maximizes the rescues per second,
$\kappa/T(R)$, at that polling: a higher rate shortens the slot but makes each forward less likely
to succeed.

\begin{theorem}[Hold-up with a blocked direct link]
\label{thm:holdup}
Let the direct link be blocked, fix the splits, and suppose that $\vz^\circ$ is the unique minimizer of
$T(R)/\kappa(\vz)$ over $\cZ$. Let $J^\circ_1\triangleq J_1^\SO(1-\epsilon_\mu,R^\circ,\alpha^\own)$,
in closed form by Proposition~\ref{prop:so}. As $\varphi\downarrow0$:
\begin{enumerate}
\item every selection $\vz^\star(\vx(\varphi))$ converges to $\vz^\circ$, so ${\mu^\star\to1-\epsilon_\mu}$;
\item $\hJ_\ns(\vx(\varphi))\to\infty$, and so does the network AoI;
\item $\hJ_1(\vx(\varphi))\to J^\circ_1$, the AoI of a node that is polled as often as the sink allows and
never forwards.
\end{enumerate}
Consequently, if the splits are those of an obedient optimum with $\varphi^\dagger_3>0$ and
$\mu^\dagger<1-\epsilon_\mu$, and if $J^\circ_1<J^\dagger_1$, then $\vx(\varphi)$ holds up the sink for every
small enough $\varphi>0$.
\end{theorem}

\begin{proof}
See Appendix~\ref{app:holdup}, which also proves Lemmas~\ref{lem:renewal} and~\ref{lem:rare}.
\end{proof}

\begin{figure*}[!t]
\centering
\includegraphics[width=\textwidth]{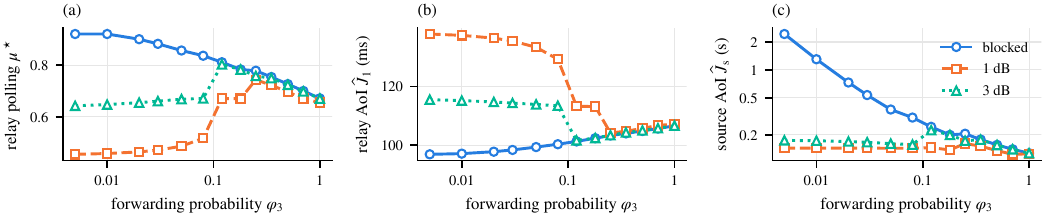}
\caption{Hold-up under the best-response sink. For each forwarding probability $\varphi_3$, the
relay's splits and $\varphi_4$ minimize its induced AoI, with the sink re-optimizing $(R,\mu)$ for
every candidate. (a) Relay polling. (b) Relay AoI. (c) Source AoI. With a blocked link the relay's
AoI falls all the way to $\varphi_3\to0$. At $1$ and $3$\,dB it falls until the sink abandons the
relay for the direct link.}
\label{fig:holdup}
\end{figure*}

The sink pays the most it can for a vanishing service. With the parameters of
Section~\ref{sec:numerical}, $R^\circ=\NhuRo$\,kbit/s (against $R^\dagger=\NobR$\,kbit/s; on a grid of $2\times10^5$ rates
$T/\kappa$ at $\mu=1-\epsilon_\mu$ first decreases and then increases, a numerical check of uniqueness), $\varphi^\dagger_3=1$,
$\mu^\dagger=\NobMu$, and $J^\circ_1=\NhuL$\,ms against $J^\dagger_1=\NobJr$\,ms: holding up the sink gains the
relay $\NhuGain\%$. At $\vz^\circ$, \eqref{eq:floorpt} holds on all of $\cA$ with a factor of at least $\NflCert$ (a finite
check that bounds each factor on $400$ subintervals by an endpoint value), so
$\epsilon_\alpha$ is also the relay's best sensing power share for its own samples in $J^\circ_1$. The test passes, with gains of $\NsensGainMin$--$\NsensGainMax\%$, in all $\NsensN$ cases
with $w_\ns\in[0.2,0.8]$ and $\epsilon_\mu\in[0.04,0.12]$. In Fig.~\ref{fig:holdup}, with re-optimized
splits, the relay's polling rises to the cap $\NhuMuMin$ and its AoI falls monotonically to $\NhuJrMin$\,ms
at $\varphi_3=\NhuPhiMin$, the smallest value searched, while the source's AoI explodes to $\NhuJsMin$\,s. Zero forwarding is no escape: with the
source unreachable, we let the sink use $(R_{\min},\mu=\epsilon_\mu)$, the weak-link limit of its
source-only allocation (see the proof of Lemma~\ref{lem:weak}), and the relay's AoI jumps to
$\overline C_1\triangleq C_1(\epsilon_\mu,R_{\min})=\NhuCbar$\,s.

\subsection{A Poor Substitute: Weak Direct Links}
\label{sec:weak}
With a finite severity, a relay that throttles too hard is abandoned: the sink revives the direct
link at a lower rate and cuts the relay's polls. The relay's best response sits just above this
point, as a monopolist's price sits just below the one at which buyers switch ($\varphi_3\approx\NhuBestOne$
and $\NhuBestThree$ at $1$ and $3$\,dB in Fig.~\ref{fig:holdup}). As the substitute vanishes, throttling
becomes extreme.

\begin{proposition}[Throttling]
\label{prop:throttle}
Fix the family's splits and $\varphi_0\in(0,1)$. Let $\cX_0$ be the set of profiles with the family's source
split and any relay policy (any splits and $\varphi_4$) with $\varphi_3\ge\varphi_0$, and let
$\cZ^\star_\infty(\vx)$ be the set of the sink's minimizers of $W^\infty(\cdot,\vx)$. Suppose that, with a
blocked link, some own-first policy $\vx(\varphi')$, $\varphi'<\varphi_0$, beats every profile in $\cX_0$
by a margin $\gamma>0$ whatever the sink's tie-breaking:
$\max_{\vz\in\cZ^\star_\infty(\vx(\varphi'))}J_1^\infty(\vz,\vx(\varphi'))
\le\inf_{\vx\in\cX_0}\ \min_{\vz\in\cZ^\star_\infty(\vx)}J_1^\infty(\vz,\vx)-\gamma$. Then there is
$\overline\varrho$ such that, for all $\varrho_{\ns\nd}\ge\overline\varrho$ and every tie-breaking rule,
the relay prefers $\vx(\varphi')$ to every profile in $\cX_0$. So every relay best
response (if one exists) has $\varphi_3^\star<\varphi_0$, and an obedient optimum in $\cX_0$ is not an
equilibrium. If the hypothesis
holds for every $\varphi_0>0$, then $\varphi^\star_3\to0$ as $\varrho_{\ns\nd}\to\infty$.
\end{proposition}

\begin{proof}
See Appendix~\ref{app:holdup}.
\end{proof}

Both the throttled source AoI and $V_\ns^\SO$ diverge as $\varrho_{\ns\nd}\to\infty$, so the comparison
with source-only operation is numerical: from moderate severities on, the relay's ``help'' leaves the
source worse off than no relay (Section~\ref{sec:num1}).

\begin{remark}[Monopoly among $M$ relays]
\label{rem:monoM}
The proofs of Theorem~\ref{thm:holdup} and Proposition~\ref{prop:throttle} use only that relay~$1$ is
the source's sole path. With $M$ relays of which only relay~$1$ forwards, each other relay's AoI is
its source-only AoI, and the proofs go through with the polling cap $1-M\epsilon_\mu$.
\end{remark}

\subsection{Partial Monopoly: Moderate Direct Links}
\label{sec:partial}
Hold-up does not require a blocked or weak direct link: in our computations it appears as soon as
the relay is moderately indispensable, from $D_1\approx\NonDthr$ on. Theorem~\ref{thm:holdup} gives a
sufficient condition for hold-up, a blocked link together with the test $J^\circ_1<J^\dagger_1$, and
Proposition~\ref{prop:throttle} one for throttling at weak links; neither condition is necessary.

To see where hold-up starts, we computed the relay's best response from $-3$\,dB up, with its splits and
$\varphi_4$ optimized on a grid (Section~\ref{sec:numerical}). Up to $D_1=\NonDsel$ ($\NonDBsel$\,dB) the
relay forwards in $s_3$, with a sensing power share of about $0.3$ rather than the floor (Table~\ref{tab:splits}), sends its own sample first in $s_4$, and is
polled no more than at the optimum: it is selfish, at a network cost of at most $\NonWsel\%$. From $D_1=\NonDthr$ ($\NonDBthr$\,dB) on, its best
response holds up the sink: it forwards in $s_3$ with probability $\NonPhiThr$ and is polled $\NonMuThr$ of
the time against $\NonMuObThr$. The onset is abrupt. The relay's AoI is almost flat in $\varphi_3$, so it gains
only $\NonGainThr\%$ over full forwarding, yet the network AoI jumps to $\NonWthr\%$ above the optimum; for
the same reason, the grid locates the onset only to within its resolution. The hold-up then deepens with
indispensability (Fig.~\ref{fig:competition}(a), (b)): at $D_1=\NonDzero$ ($0$\,dB), $\varphi_3=\NgPhiZero$ and
the gap is $\NonWzero\%$.

\section{A Single Relay: Freshness-for-Access Contracts}
\label{sec:contract}

\emph{Scope: $M=1$.} Definition~\ref{def:contract} holds for any $M$. Theorem~\ref{thm:impl} is stated for one relay, the monopoly case of
Section~\ref{sec:holdup}; Proposition~\ref{prop:full} extends it to any $M$.

Hold-up arises because the best-response rule moves the allocation in the relay's favor whenever
the relay forwards less. A rule immune to this fixes the allocation in advance and conditions it on
outcomes the nodes are responsible for: the source's AoI, which depends on the relay's forwarding,
and the relay's AoI, which depends on the source's split through overhearing. Both depend only on
timestamps that the sink observes.

\begin{definition}[Contract]
\label{def:contract}
A \emph{freshness-for-access contract} is a tuple $(\vz_C,\boldsymbol\tau,\vz_P)$, where
$\boldsymbol\tau=(\tau_i)_{i\in\mathcal S}$ assigns targets to a set $\mathcal S$ of monitored nodes. The
sink operates at the cooperative allocation $\vz_C$ as long as $J_i(\vz_C,\vx)\le\tau_i$ for every
$i\in\mathcal S$. Otherwise it reverts to \emph{source-only operation}: it polls according to the
source-only allocation $\vz_P$ and discards forwarded packets. (When the direct link is blocked,
$\vz_P=(R_{\min},\mu_j=\epsilon_\mu\text{ for every relay})$, the weak-link limit of the source-only allocation;
see Lemma~\ref{lem:weak}.) We call $\mathcal S=\{\ns\}$ a \emph{source target} and $\mathcal S$ containing
every node a \emph{full target}. Node $i$'s payoff is $J_i(\vz_C,\vx)$ if all targets are met and its
AoI under source-only operation otherwise. An equilibrium of the contract game is a profile from
which no node gains by a unilateral change of policy.
\end{definition}

Definition~\ref{def:contract} treats the long-run AoIs as known to the sink. In practice the sink would
estimate them from timestamps over long windows of slots; we do not analyze the estimation error.

Let $V^P_i$ be the lowest AoI node $i$ can reach under source-only operation, over all its policies and
whatever the other nodes do; after a missed target, node $i$ obtains at least $V^P_i$. The source's AoI then
depends only on its split, so $V^P_\ns=V^\SO_\ns$. A forward, although discarded, lets a relay skip its own
transmission and sense with a larger sensing power share, which no non-forwarding policy can do. So $V^P_j\le V^\SO_j$,
and the inequality can be strict (Appendix~\ref{app:weak}). In all $\NvpN$ cases we
computed (Sections~\ref{sec:whenfail} and~\ref{sec:numerical}), the best policy never forwards and
$V^P_j=V^\SO_j$; our results use $V^P_j$ throughout. A node that keeps every target met solves
\begin{equation}
\min_{\text{own policy}}J_i(\vz_C,\vx)\quad\text{s.t.}\quad J_{i'}(\vz_C,\vx)\le\tau_{i'},\ i'\in\mathcal S.
\label{eq:cbr}
\end{equation}
The allocation does not respond to the relay's forwarding level, so throttling no longer buys access.
At the same time, a source target makes forwarding \emph{necessary}: by Lemma~\ref{lem:renewal}, with a
blocked direct link it requires a rescue rate of at least $T/(2\tau_\ns)$ at every profile that satisfies
Assumption~\ref{ass:reach}.

\subsection{Implementation of the Obedient Optimum}

\begin{theorem}[Implementation]
\label{thm:impl}
Let $M=1$, let $(\vz^\dagger,\alpha_\ns^\dagger,\vx_1^\dagger)$ minimize $W$ jointly, and consider the
full-target contract with $\vz_C=\vz^\dagger$, $\tau_\ns=J_\ns^\dagger$, and $\tau_1=J_1^\dagger$.
\begin{enumerate}
\item $\alpha_\ns^\dagger$ solves the source's problem~\eqref{eq:cbr} against $\vx_1^\dagger$, and $\vx_1^\dagger$
solves the relay's problem~\eqref{eq:cbr} against $\alpha_\ns^\dagger$.
\item If $J_\ns^\dagger\le V^P_\ns$ and $J_1^\dagger\le V^P_1$, then $(\alpha_\ns^\dagger,\vx_1^\dagger)$ is an
equilibrium of the contract game.
\item This equilibrium is win--win relative to source-only operation if and only if
$J^\dagger_\ns<V^\SO_\ns$ and $J^\dagger_1<V^\SO_1$.
\end{enumerate}
\end{theorem}

\begin{proof}
(1) Suppose some $\vx'_1$ had $J_\ns(\vz^\dagger,\alpha^\dagger_\ns,\vx'_1)\le J^\dagger_\ns$ and
$J_1(\vz^\dagger,\alpha^\dagger_\ns,\vx'_1)<J^\dagger_1$. Then $W(\vz^\dagger,\alpha^\dagger_\ns,\vx'_1)<W^\dagger$,
contradicting optimality. The same argument, with the roles exchanged, applies to a source split
$\alpha'_\ns$ with $J_1\le J_1^\dagger$ and $J_\ns<J_\ns^\dagger$. (2) A unilateral deviation by node $i$ either
keeps both targets met, and then by item~1 node $i$'s AoI is at least $J_i^\dagger$, or misses one, and
then node $i$ obtains at least $V^P_i\ge J^\dagger_i$. (3) This restates the definitions.
\end{proof}

Theorem~\ref{thm:impl} proves existence by construction, without a fixed-point theorem or convexity,
which the AoIs lack: compute the obedient optimum, set each target to its AoI, and check two
inequalities. The proof never uses the decoding model, so the theorem also holds if the sink combines copies,
with all AoIs and fallback values computed in that model. Two features of the contract matter: targets on both nodes, and discarding forwards after a missed
target. Under a source target alone, the source's obedient split need not be its best response, since the source ignores the relay's AoI. And if
forwards were still credited during the punishment, the source could gain by missing its target on
purpose, because source-only polling with a relay that keeps forwarding can serve it better than the
optimum (with the parameters of Section~\ref{sec:numerical}, at $-6$ and $-3$\,dB).

\begin{remark}[Computing the obedient optimum]
\label{rem:compute}
Minimizing $W$ is a nonconvex problem in $6M+2$ variables (at $0$\,dB, $W$ at the midpoint of two
feasible designs exceeds their average by $\NncPct\%$). Each evaluation is exact (Theorem~\ref{thm:exact}), but
the number of modes grows fast with $M$ (Remark~\ref{rem:size}), and we have no certificate of global
optimality: we use multi-start local search (Section~\ref{sec:numerical}). The contract degrades gracefully if the computed design
$(\tilde\vz,\tilde\vx)$ is not optimal. With $\vz_C=\tilde\vz$ and full targets
$\tau_i=J_i(\tilde\vz,\tilde\vx)$, every profile that meets all targets has
$W\le W(\tilde\vz,\tilde\vx)$. If also $\tau_i\le V^P_i$ for every node, the argument of item~2 shows that the
only profitable deviations from $\tilde\vx$ keep every target met, and each of them lowers $W$. An
imperfect optimization thus never costs more than the design it computed; it may only lose the
equilibrium property of Theorem~\ref{thm:impl}.
\end{remark}

\subsection{Weak Direct Links}
\label{sec:weakdl}
As the direct link weakens, source-only operation collapses, and the contract inherits the gain,
with a guarantee against every deviation.

\begin{lemma}[Weak-link benchmark]
\label{lem:weak}
As $\varrho_{\ns\nd}\to\infty$ with the other severities fixed, $V^\SO_\ns\to\infty$,
$V^\SO_1\to\overline C_1$, and $\liminf V^P_1\ge\underline C_1$, where
$\underline C_1=T(R_{\min})\big[2+1/(2\bar n_1)\big]$ and
$\bar n_1=\epsilon_\mu\exp[-\theta(R_{\min})\varrho_{1\nd}/(1-\epsilon_\alpha)]$, the limit of the largest
delivery rate relay~$1$ can reach.
\end{lemma}

\begin{corollary}[Participation with a margin]
\label{cor:weak}
Let $(\vz_0,\overline\vx)$ be any design with $\overline\varphi_3>0$, let $\overline W\ge W^\infty(\vz_0,\overline\vx)$
be an upper bound on its blocked-link cost, and suppose $\underline\gamma\triangleq\underline C_1-\overline W/w_1>0$.
Then for all sufficiently large $\varrho_{\ns\nd}$, the obedient profile is a win--win equilibrium of the
contract of Theorem~\ref{thm:impl}, and $V^P_1-J^\dagger_1\ge\underline\gamma-o(1)$.
\end{corollary}

\begin{proof}
See Appendix~\ref{app:weak}, which also proves Lemma~\ref{lem:weak}.
\end{proof}

For the parameters of Section~\ref{sec:numerical}, the design $\vz_0=(16\,\mathrm{kbit/s},0.61)$
and $\overline\vx=(\alpha_\ns,\alpha^\own,\alpha^\fwd_3,\alpha^\fwd_4,\varphi_3,\varphi_4)=(0.57,0.22,0.43,0.08,1,1)$ gives $\overline W=\NwitU$\,s and $\underline C_1=\NwitClow$\,s,
hence $\underline\gamma\ge\NwitMargin$\,s.

\section{Multiple Relays: When Are Contracts Needed?}
\label{sec:multi}

\emph{Scope: $M\ge2$.} With one relay a contract is indispensable. With several, competition can do
part of its work: a relay that withholds forwards can lose polls to its rivals. We ask when
competition suffices (Section~\ref{sec:market}), how a contract extends to any $M$
(Section~\ref{sec:full}), and hence when a contract is worth using (Section~\ref{sec:whenfail}).
The propositions hold for any $M$; the computations are for two and three relays.

\subsection{Competition and Market Power}
\label{sec:market}
Theorem~\ref{thm:holdup} rests on the relay being the source's only path, so that throttling
threatens the source's AoI without bound. When another relay also forwards, the sink can buy the
source's freshness from it instead.

\begin{proposition}[A forwarding rival bounds the source's AoI]
\label{prop:market}
Let $M\ge2$, let the direct link be blocked, and fix the source's split and the other relays'
policies $\vx_{-1}$, where some relay $j\ne1$ forwards ($\varphi_{j,3}>0$). Then, for any $M$:
\begin{enumerate}
\item all AoIs are finite and continuous on $\cZ\times\cX_1$, including at the non-forwarding
policies of relay~$1$;
\item $\sup_{\vx_1\in\cX_1}\hJ_\ns(\vx)\le w_\ns^{-1}\max_{\vx_1\in\cX_1}\min_{\vz\in\cZ}W(\vz,\vx)<\infty$;
\item if the sink's best response is unique for every $\vx_1\in\cX_1$, then $\hJ_1$ is continuous on
$\cX_1$, and relay~$1$ has a best response.
\end{enumerate}
\end{proposition}

\begin{proof}
See Appendix~\ref{app:market}.
\end{proof}

Items~2 and~3 contrast with Theorem~\ref{thm:holdup} and Fig.~\ref{fig:holdup}: the source's AoI
stays bounded whatever relay~$1$ does, and relay~$1$ has a best response. Unbounded hold-up thus needs
a monopoly, whatever the number of relays. The proposition does not say that relay~$1$ forwards
fully: how much it throttles depends on how good a substitute its rivals are, which we now compute
for two and three relays.

\begin{figure}[!t]
\centering
\begin{tikzpicture}[font=\scriptsize, >=Latex,
  nd/.style={draw, rounded corners=2pt, minimum width=1.05cm, minimum height=0.55cm, align=center, fill=white, font=\footnotesize},
  bx/.style={draw, rounded corners=2pt, align=center, fill=gray!6, text width=2.45cm, inner sep=2pt},
  vary/.style={->, thick, orange!85!black}]
\node[nd, minimum width=0.7cm] (s) at (0,0) {$\ns$};
\node[nd] (r1) at (2.15,0.95) {relay $1$};
\node[nd] (r2) at (2.15,-0.95) {relay $2$};
\node[nd, minimum height=0.8cm] (d) at (4.3,0) {sink $\nd$};
\draw[->, densely dashed, gray] (s) -- node[above, pos=0.5, text=black, fill=white, inner sep=1pt] {$\varrho_{\ns\nd}{:}\ \infty$, $0$, $3$\,dB} (d);
\draw[->] (s) -- node[above left, inner sep=1pt] {$0.08$} (r1);
\draw[->, thick] (r1) -- node[above right, pos=0.3, inner sep=1pt] {$0.12$} (d);
\draw[vary] (s) -- node[below left, pos=0.62, inner sep=1pt, text=orange!85!black] {$\varrho_{\ns2}{:}\,0.08{\to}6$} (r2);
\draw[vary] (r2) -- node[below right, inner sep=1pt, text=orange!85!black] {$\varrho_{2\nd}{:}\,0.12{\to}1$} (d);
\node[violet, align=center, above=0.04cm of d] {$R,\mu_1,\mu_2$};
\node at (2.15,-1.75) {(a)};
\node[bx] (b1) at (6.6,0.95) {relay $1$: best of $216$ policies $\vx_1$};
\node[bx] (b2) at (6.6,-0.95) {relay $2$: best of $216$ policies $\vx_2$};
\node[violet, align=center, text width=2.6cm] (sk) at (6.6,0) {each candidate: sink\\re-optimizes $(R,\mu_1,\mu_2)$};
\draw[->] (b1.east) to[bend left=40] (b2.east);
\draw[->] (b2.west) to[bend left=40] (b1.west);
\node at (6.6,-1.75) {(b)};
\end{tikzpicture}
\caption{The two-relay setup. (a) Relay~$1$ keeps the base links; degrading one of relay~$2$'s links
(orange) raises relay~$1$'s indispensability $D_1$. (b) Alternating best responses, from full and from
minimal forwarding, until neither relay moves (at most $24$ moves).}
\label{fig:setup2}
\end{figure}
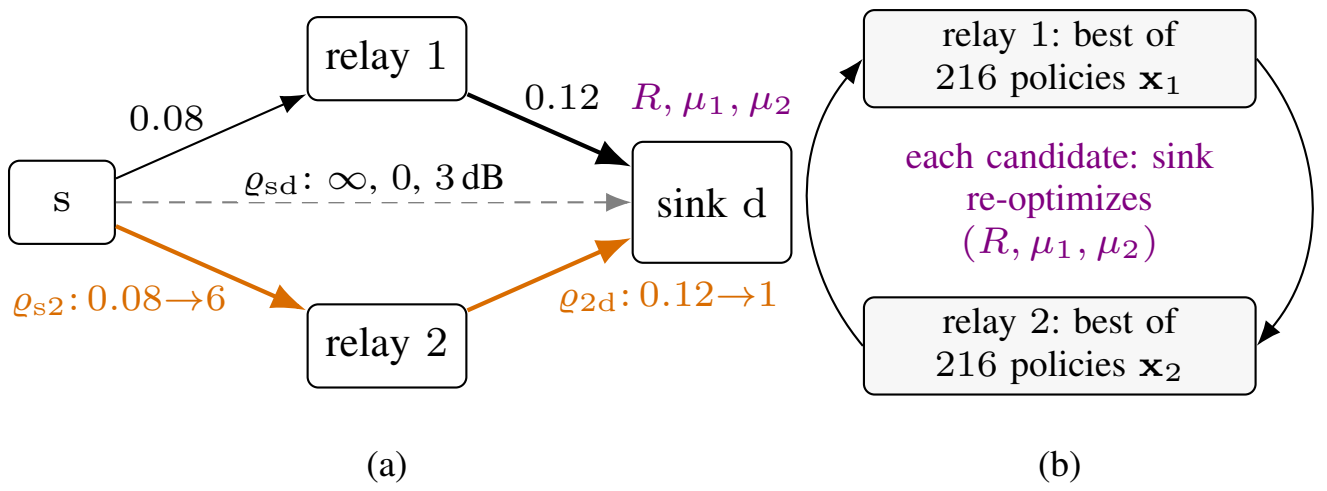

\emph{Setup ($M=2$, Fig.~\ref{fig:setup2}).} Relay~$1$ has the base links of Table~\ref{tab:params}. Relay~$2$ hears the source less
well (larger $\varrho_{\ns2}$) or reaches the sink less well (larger $\varrho_{2\nd}$); the source's
split is $\epsilon_\alpha$. Each relay chooses among $216$ policies
($9$ values of $\varphi_{j,3}\in[0.01,1]$, own splits $0.08$ and $0.3$, forwarding splits
$\alpha^\fwd_{j,3}\in\{0.08,0.2,0.3,\dots,0.6\}$ with $\alpha^\fwd_{j,4}=\epsilon_\alpha$, $\varphi_{j,4}\in\{0,1\}$),
and the sink re-optimizes $(R,\mu_1,\mu_2)$ for every candidate. An equilibrium is a profile that neither
best response moves. Best responses start from the outcomes on a $72$-policy subgrid (forwarding splits $0.08$,
$0.4$; from full and low forwarding), where we checked all $72^2$ profiles of cycling configurations. Relay~$j$'s
indispensability $D_j$ is the ratio of Definition~\ref{def:indisp} with the other relays' policies fixed;
relay~$1$'s market power is $D_1$ with the rivals forwarding fully.

\begin{figure*}[!t]
\centering
\includegraphics[width=\textwidth]{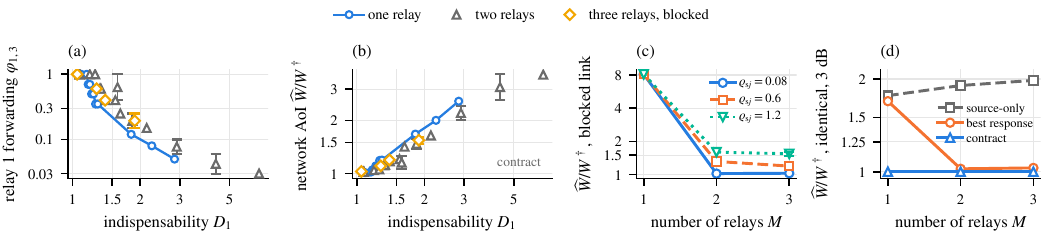}
\caption{The best-response sink with one to three relays. (a), (b) Against relay~$1$'s indispensability $D_1$:
one relay (Section~\ref{sec:partial}; severities from $-3$\,dB up), two relays with one of relay~$2$'s links degraded, and three relays with two identical rivals
whose source link is degraded (blocked direct link). Bars: range over a best-response
cycle (for two relays, no pure equilibrium among all $72^2$ profiles of the subgrid). (a) Relay~$1$'s equilibrium forwarding. (b) Network
AoI relative to the obedient optimum, which a contract attains (dotted). (c) Against the number of relays $M$, blocked direct link, for rivals' source-link severity
$\varrho_{\ns j}$. (d) Identical relays at $3$\,dB: network AoI relative to the optimum under source-only
operation, under the best-response sink, and under the full-target contract, which makes the optimum an
equilibrium.}
\label{fig:competition}
\end{figure*}

\emph{A good substitute disciplines both relays.} With symmetric relays, both starts reach full
forwarding in $s_3$ and own-first in $s_4$, with network AoI only $\NcmpSymGap\%$ above the optimum (also
at $0$ and $3$\,dB). Here $D_1=\NcmpSymD$: if relay~$1$ stopped forwarding, the sink would move polls to
the rival, cutting relay~$1$'s share from $\NcmpWhMuFull$ to $\NcmpWhMuNone$ and raising its AoI by
$\NcmpWhJrPct\%$. Withholding loses access instead of buying it.

\emph{Market power brings hold-up back.} Throttling is governed by $D_1$, whichever of relay~$2$'s links
is weak (Fig.~\ref{fig:competition}(a), (b)). Of the $\NcmpN$ two-relay configurations, all with
$D_1\le\NcmpDfullMax$ have full forwarding and all with $D_1\ge\NcmpDthrMin$ throttle (in one cycle, at some of
its profiles), close to a
single relay's onset ($\NonDsel$ to $\NonDthr$). As there,
the onset is abrupt, from $1$ to $0.4$ or $0.6$, as relay~$1$'s induced AoI is almost flat in its forwarding.
Beyond it the sink pays with polls, and the network AoI reaches $\NcmpWmax$ times the optimum once relay~$2$
hardly overhears. Relays also shirk on power: in $\NfineShirk$ configurations relay~$1$ forwards with a sensing
power share of up to $\NfineAfMax$ (so with less transmit power), even when it forwards every cached packet. The finer split grid keeps every
equilibrium and cycle of the subgrid. Competition thus
cures hold-up only where no relay is indispensable.

\emph{Cycles.} In $\NcmpCycles$ configurations best responses cycle, and no profile of the subgrid is a pure equilibrium:
the sink jumps between an allocation leaning on relay~$1$ and one leaning on relay~$2$ at a lower rate
that suits its weak link, so relay~$1$ throttles, relay~$2$ tips the sink over, relay~$1$ forwards more,
and relay~$2$ relaxes (the bars in Fig.~\ref{fig:competition}).

\emph{More relays.} For three relays (sizes in Remark~\ref{rem:size}; we stop there), relay~$1$ keeps
the base links and gets two identical rivals. The relays choose among the $36$ policies of the subgrid
with own split $\epsilon_\alpha$ (as do one and two relays in Fig.~\ref{fig:competition}(c), (d)), best
responses start from full forwarding, and the sink's coarser polling grid matched a wider search on
$\NvsmN$ profiles. Best responses reach a pure equilibrium except with weak rivals
($\varrho_{\ns j}=1.2$), where they cycle, as for two relays with a weak rival; either way the outcomes lie on
the two-relay curves against $D_1$ (Fig.~\ref{fig:competition}(a), (b)). Each rival lowers $D_1$, even a weak one: with rivals at
$\varrho_{\ns j}=0.6$ and a blocked link, $D_1$ falls from $\infty$ to $\NmmSixTwoD$ and $\NmmSixThreeD$ for
$M=1,2,3$, and relay~$1$ forwards more (Fig.~\ref{fig:competition}(c)). With identical relays at $3$\,dB, the best-response sink is $\NmmTdOne\%$
above the optimum for one relay but $\NmmTdTwo\%$ and $\NmmTdThree\%$ for two and three
(Fig.~\ref{fig:competition}(d)). In these computations indispensability, not the number of relays, governs
throttling.

\subsection{Full Targets for Any Number of Relays}
\label{sec:full}
Theorem~\ref{thm:impl} extends to any $M$ when every node has a target.

\begin{proposition}[Full targets, any $M$]
\label{prop:full}
Let $(\vz^\dagger,\alpha^\dagger_\ns,\vx^\dagger)$ minimize $W$ jointly, and consider the full-target contract
with $\vz_C=\vz^\dagger$ and $\tau_i=J^\dagger_i$ for every node $i$.
(i) If $J^\dagger_i\le V^P_i$ for every node, the obedient profile is an equilibrium.
(ii) Every profile that meets all targets at $\vz^\dagger$ is network-optimal.
\end{proposition}

\begin{proof}
(i) As in Theorem~\ref{thm:impl}: a node that kept every other target met and lowered its own AoI
would lower $W$ below $W^\dagger$, and a node that misses a target obtains at least $V^P_i\ge J^\dagger_i$.
(ii) Meeting all targets gives $W\le\sum_iw_iJ^\dagger_i=W^\dagger$, and $W\ge W^\dagger$ by optimality.
\end{proof}

By (ii), meeting every target costs no network AoI, whichever relays do the forwarding. Equilibria in
which targets are missed and no single node can restore them are not excluded.

\subsection{When Are Contracts Needed?}
\label{sec:whenfail}
For any $M$, the full target implements the optimum whenever every node's participation condition
holds (Proposition~\ref{prop:full}). With identical relays it holds in all $\NmvN$ cases computed ($M=1,2,3$;
$-3$, $0$, $3$\,dB, blocked). One good relay already rescues the source, so the optimum changes little with
$M$ ($J^\dagger_\ns=\NmvJsOne$, $\NmvJsTwo$ and $\NmvJsThree$\,ms at $3$\,dB), while source-only operation degrades
as more nodes share the channel; the contract thus gains more with each relay (Fig.~\ref{fig:competition}(d)):
over source-only operation at $0$\,dB, $\NmvGsOne$, $\NmvGsTwo$ and $\NmvGsThree\%$ for the source and
$\NmvGrOne$, $\NmvGrTwo$ and $\NmvGrThree\%$ for each relay. Where competition works, however, a contract
recovers only a few percent over the best-response sink, at the price of monitoring and of possible equilibria with missed
targets.

This suggests a hybrid rule. The sink knows the model, so it can compute each relay's
market power $D_j$ (Definition~\ref{def:indisp}, with the rivals forwarding fully): if $\max_jD_j$ is small it keeps the best-response
rule, and otherwise it offers a contract. In our configurations a threshold between $\NhybDlo$ and $\NhybDhi$ separates the two cases:
the best-response rule is used in $\NhybBR$ of the $\NcmpN$ configurations and stays within
$\NhybMax\%$ of the optimum, and the contract covers the other $\NhybCtr$. Contracts are thus needed
where some relay is indispensable, as can happen with many relays when one is the source's only good
path (Remark~\ref{rem:monoM}). The threshold is computed for $M=2$; with three relays it also works as long as the
threshold does not exceed $D_1=\NmmFqThreeD$, at which relay~$1$ already throttles (Fig.~\ref{fig:competition}(a)).

\section{Numerical Results}
\label{sec:numerical}

\begin{table}[!t]
\centering\footnotesize
\caption{Parameters}
\label{tab:params}
\begin{tabular}{@{}lp{5.6cm}@{}}\toprule
Packet, bandwidth & $L=256$\,bit, $B=20$\,kHz\\
Rate range & $R\in[4,64]$\,kbit/s\\
Floors & $\epsilon_\mu=\epsilon_\alpha=0.08$\\
Weights & $w_\ns=0.65$, $w_j=0.35/M$\\
Sensing laws & $\lambda_\ns(\alpha)=2+14\alpha^{1.25}$, $\lambda_j(\alpha)=1.5+11\alpha^{1.10}$\,s$^{-1}$\\
Severities & $\varrho_{\ns j}=0.08$, $\varrho_{j\nd}=0.12$ (base); $\varrho_{\ns\nd}$ swept\\\bottomrule
\end{tabular}
\end{table}

\emph{Setup and methods.} Table~\ref{tab:params} lists the parameters.
Every AoI is an exact solution of~\eqref{eq:linear}. The obedient optimum is the best of several local
searches ($16$ L-BFGS-B starts for one relay, SLSQP for more). Restarts from the $8$ best of $\NgsGrid$ grid
policies and $24$ random points ($M=1$) and from random points ($M=2,3$) never improved it by a relative $10^{-9}$ (evidence, not proof,
that it is global; Remark~\ref{rem:compute}). The sink's best response is a grid search over $(R,\bmu)$
followed by a local search from the best grid point below and above $30$\,kbit/s, since $W$ can have a
local minimum in each (a low rate revives a weak link). With one relay, the relay's best response scans
$13$ values of $\varphi_3$ and $36$ combinations of splits and $\varphi_4$; source and relay alternate until
the source's split changes by less than $0.01$, and constrained best responses under a contract use SLSQP
from several starts, including the obedient policy. Best responses are computed on policy grids, so
equilibria are equilibria on the grid; a step-$0.05$ grid moves relay~$1$'s best response at
$\varrho_{2\nd}=0.5$ from $\NfsGrid$ to $\NfsBest$ and lowers its AoI by only $\NfsGain$\,ms.

\begin{figure}[!t]
\centering
\includegraphics[width=\linewidth]{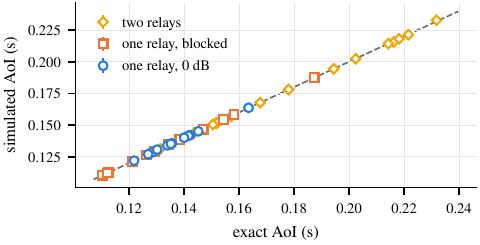}
\caption{Exact AoIs against slot-level simulation (means and 95\% confidence intervals of 10
runs) for $\NvalPol$ random policies. Dashed: identity.}
\label{fig:validation}
\end{figure}

\emph{Validation.} Fig.~\ref{fig:validation} compares~\eqref{eq:exactaoi} with slot-level
simulations that track generation times directly ($10$ runs of $10^6$ slots), for $\NvalPol$ random policies with one relay, with and without a direct link, and with two relays. The median relative error is $\NvalMed\%$ and
the largest is $\NvalMax\%$; $\NvalIn$ of $\NvalN$ exact values lie inside the simulations' 95\%
confidence intervals (Student $t$). A simulator for any $M$ agrees as well for $\NvthPol$ random three-relay policies
(median $\NvthMed\%$; $\NvthIn$ of $\NvthN$ inside).

\subsection{One Relay}
\label{sec:num1}

\begin{figure*}[!t]
\centering
\includegraphics[width=\textwidth]{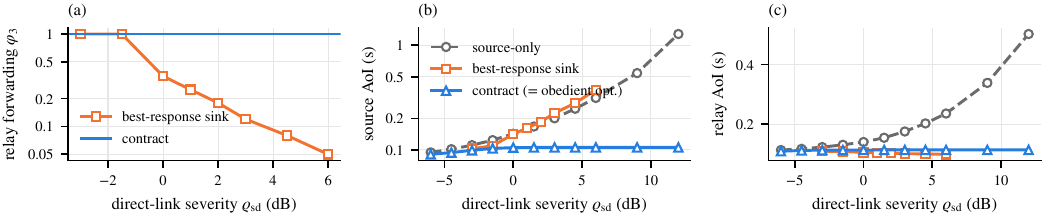}
\caption{Outcomes across direct-link severity. Best-response sink: equilibrium of alternating source
and relay best responses. Contract: the obedient optimum, an equilibrium of Theorem~\ref{thm:impl}'s contract
at every severity; under a source target alone ($\tau=J^\dagger_\ns$), constrained best responses also return to it. (a) Relay forwarding. (b) Source AoI. (c)
Relay AoI.}
\label{fig:sweep}
\end{figure*}

\emph{The obedient optimum.} The optimal rate is interior, $\NobRlow$--$\NobRhigh$\,kbit/s across
severities. A higher rate shortens slots and a lower one eases decoding. Transmitting nodes put
almost all their power into transmission: every optimal sensing power share sits at the floor $\epsilon_\alpha$, and sensing
happens in the slots in which a node does not transmit (cf.\ Proposition~\ref{prop:split}, for SO operation). Once the direct link is dead at the
optimal rate (above about $1.5$\,dB), the optimum barely changes: $R^\dagger=\NobR$\,kbit/s,
$\mu^\dagger=\NobMu$, $J_\ns^\dagger=\NobJs$\,ms, $J_1^\dagger=\NobJr$\,ms.

\begin{table}[!t]
\centering\footnotesize
\caption{The relay's sensing power shares when it transmits (one relay, $0$\,dB unless noted)}
\label{tab:splits}
\begin{tabular}{@{}lccc@{}}\toprule
& own & fwd., $s_3$ & fwd., $s_4$\\\midrule
Obedient optimum & $0.08$ & $0.08$ & $0.08$\\
Relay's choice at $\vz^\dagger$, forward first & $0.08$ & $\NprivFF$ & $0.08$\\
\quad own sample first & $0.08$ & $\NprivOwn$ & --\\
Best-response sink, $-3$, $-1.5$\,dB & $0.08$ & $\NselA$, $\NselB$ & --\\
\quad from $0$\,dB ($\varphi_3$ throttled) & $0.08$ & $0.08$ & --\\\bottomrule
\end{tabular}
\end{table}

\emph{Power splits.} The floor binds in every state: from $-3$\,dB to a blocked link, fixing every sensing power share at $0.3$ or
$0.5$ raises $W$ by $\NfixAlo$--$\NfixAhi\%$ or $\NfixBlo$--$\NfixBhi\%$. Sensing power shares exceed the floor only where
sensing outweighs the link's margin: in source-only operation at weak direct links the sink lowers the rate
and the relay's best sensing power share rises to $\NsoSplMax$, and with every severity $10$\,dB smaller the optimum runs at
the rate cap with sensing power share $\NregF$ when forwarding in $s_3$. A selfish relay treats its two
forwarding states differently (Table~\ref{tab:splits}). In $s_4$ a failed forward delays its own sample, so it keeps the floor.
In $s_3$ it has nothing of its own to send: at $\vz^\dagger$ ($-3$, $0$\,dB, blocked), forwarding first, it would raise its sensing power share when forwarding in $s_3$ to
$\NprivFFlo$--$\NprivFFhi$ ($\NprivFF$ at $0$\,dB); sending its own sample first, to $\NprivOwn$, which at $0$\,dB raises the source's AoI from
$\NprivJsA$\,ms to $\NprivJsB$\,s. Against the best-response sink, below the hold-up onset it forwards
everything with sensing power share $\NselA$--$\NselB$; from $0$\,dB on it throttles $\varphi_3$ instead.

\emph{Best-response sink against contract.} In Fig.~\ref{fig:sweep}, the alternating best responses
under the best-response sink $\NgameStatus$ at every severity, and forwarding is throttled more as
the relay's indispensability grows (Section~\ref{sec:partial}), to $\varphi_3=\NgPhiSix$ at $6$\,dB and the
smallest value tried with a blocked link. From $\NgameWorseFrom$\,dB on the source is worse off than under
source-only operation, by $\NgWorseThree\%$ at $3$\,dB and $\NgWorseSix\%$ at $6$\,dB, where its AoI is
$\NgRatioSix$ times the optimum's and the network cost is $\NgWSixPct\%$ above the optimum.

The contract removes all of this: by Theorem~\ref{thm:impl} the obedient optimum is an equilibrium,
which is win--win at every severity we computed. Over source-only operation, the source and the relay gain $\NwinSMsix\%$
and $\NwinRMsix\%$ at $-6$\,dB, $\NwinSZero\%$ and $\NwinRZero\%$ at $0$\,dB, $\NwinSSix\%$ and
$\NwinRSix\%$ at $6$\,dB, and $\NwinSBlk\%$ and $\NwinRBlk\%$ with a blocked link, where the source-only
sink starves the relay (AoI $\NsoVrBlk$\,s), the regime certified by Corollary~\ref{cor:weak}.

\section{Conclusion}
\label{sec:conclusion}

With a single relay, a sink that minimizes network AoI rewards the relay for helping \emph{less}.
The relay is a monopolist: with a blocked direct link, vanishing forwarding earns it maximal polling,
and comparing one closed-form AoI with the optimum's certifies its gain. In our computations hold-up starts once the relay is
moderately indispensable, and the source can end up worse off than without a relay. Freshness targets equal to the optimum's AoIs remove this
hold-up and make the network optimum an equilibrium, for any $M$, whenever every node prefers it to
source-only operation. With several relays,
hold-up needs market power: a forwarding rival bounds the source's AoI, and for two and three relays a good
rival disciplines a would-be throttler until one relay becomes indispensable, which the sink can
test.

\emph{Limitations and future work.} We assume stationary policies, decoding without combining, a sink
that knows the model, and AoIs known exactly to the sink. We compute thresholds for up to three relays;
larger networks, several sources, estimating the AoIs from timestamps, combining at the sink, and online
learning are open.

\appendices
\section{Proof of Theorem~\ref{thm:exact}}
\label{app:exact}
(a) Actions depend on the beginning-of-slot buffers, which the mode records; acquisition and decoding
probabilities depend only on actions and splits; and
new packets are the newest, so the order of live packets is preserved.

(b) \emph{Regeneration.} We exhibit $k_0\le M+5$ and $\chi>0$ such that, from every
$(m,\vy)$, some sequence of slot outcomes of probability at least $\chi$ leads to one
fixed state $(m^\circ,\vy^\circ)$ (all buffers empty, all ages fixed), which depends only on the path used. We use the path that Assumption~\ref{ass:reach} names (either
one when both exist); ages are at the start of the slot that follows the path. Under Rayleigh fading
each decoding outcome below has positive probability unless the assumption excludes it.
\emph{Direct path.} Slot 1: the source is polled and acquires a sample; if $\Bs$
was empty it is silent, and otherwise it sends its buffered sample, which the sink fails to decode.
Either way $\Bs$ holds the new sample at slot 2. Slot 2: the source is polled, sends that sample,
which the sink decodes, and acquires nothing; every relay acquires. This sets $\delta_\ns=2$ at
slot 3, empties $\Bs$, discards every cache, and fills every own buffer.
Slots $3,\dots,M+2$: relay $j$ is polled in slot $2+j$, is in $s_2$, sends its buffered sample,
which the sink decodes, and acquires nothing; no other node acquires.
\emph{Relay path} (any $\bar p_{\ns\nd}<1$; no step needs a direct delivery). Slots 1--2 are as above,
except that in slot 2 the sink fails, only relay $j$ of Assumption~\ref{ass:reach} decodes, and no relay acquires.
Relay $j$ now caches the source's newest packet, which is also in $\Bs$. Slots 3--4: the rescue
happens in slot 4 along one of two paths. If relay $j$ is in $s_4$ and $\varphi_{j,4}<1$, it is
polled in slot 3, sends its own sample without forwarding (decoded), and forwards in slot 4.
Otherwise the source is polled in slot 3 (it resends the same packet, which fails at the sink
and changes nothing), and relay $j$ forwards in slot 4 (possible because $\varphi_{j,3}>0$ in
$s_3$, or $\varphi_{j,4}=1$ in $s_4$). The forward is decoded. This fixes $\delta_\ns$, removes
the packet from $\Bs$, and discards every cache. No node acquires in slots
3--4. Slot 5: the source (now empty) is polled and stays silent without acquiring; every relay
acquires. Slots $6,\dots,M+5$: the own-buffer slots of the direct path.
Each path has a fixed length, $k_0=M+2$ (direct) or $M+5$ (relay). Its branches (slot~1, and slots~3--4 of
the relay path) depend on the starting state but deliver the same samples: the source's sample acquired in
slot~1, and the relays' samples acquired in slot~2 (direct) or slot~5 (relay). So every starting state reaches
the same final state: all buffers and caches empty, $\delta_j=M+1$ for every relay, and $\delta_\ns=M+2$
(direct) or $M+5$ (relay).

Each step of either path has
probability bounded below independently of the ages, so
$\Pr\{(\Theta_{k+k_0},\vy_{k+k_0})=(m^\circ,\vy^\circ)\mid(\Theta_k,\vy_k)\}\ge\chi$. This is a Doeblin condition, so the stationary law exists and is unique. Since
$\|\vy_{k+1}\|_\infty\le\|\vy_k\|_\infty+1$ and the ages reset at $(m^\circ,\vy^\circ)$, the stationary ages are
dominated by $k_0$ times a geometric variable, and all moments are finite.

\emph{Linear system.} Taking expectations of~\eqref{eq:affine} on $\{\Theta_k=m,\Theta_{k+1}=m'\}$ and
using the independence of outcomes from ages gives
$\vm_{m'}=\sum_m\bPhi_{m'm}\vm_m+\mathbf r_{m'}$, that is, $(\mathbf I-\bPhi)\vm=\mathbf r$. Each column of
$\bPhi^N$ is the expected number of components at time $N$ that descend, through copies, from the
component that indexes it. That number is at most $q_{\max}=\max_mq_m$, and it is zero if a
regeneration occurred. Hence $\|\bPhi^{N}\|_1\le q_{\max}(1-\chi)^{\lfloor N/k_0\rfloor}$ and
$\spr(\bPhi)\le(1-\chi)^{1/k_0}<1$, so the solution is unique.

(c) and (d) follow from~\eqref{eq:aoi} and ergodicity.
(e) Use the regeneration path of the fixed path of Assumption~\ref{ass:reach}. Its probability, and so
$\chi$, is bounded below on the compact set; the relay path uses only sink failures of the source, so this
allows $\bar p_{\ns\nd}\to0$. Take the modes of an unblocked link throughout (at $\bar p_{\ns\nd}=0$ the extra
outcomes have probability zero). Each $\Pr_m\{\omega\}$ is continuous in the primitives and continuously differentiable in the policy
variables. With $\chi$ bounded below, $\bnu$ is the unique solution of a full-rank linear system and
$\spr(\bPhi)\le(1-\chi)^{1/k_0}$, so $\bnu$ and $\vm=(\mathbf I-\bPhi)^{-1}\mathbf r$ inherit both
properties.

\section{Proof of Proposition~\ref{prop:split}}
\label{app:split}
In~\eqref{eq:so}, $d=\xi p$, $e=(1-b)\xi p$ and $1-c=(1-\xi)a+\xi(p+b-pb)$. Only $p$ and
$b=g_i(\alpha,R)$ depend on $\alpha$, and
\[
\frac{\partial J^\SO_i}{\partial p}=-T(R)\,\Omega_p,\qquad \frac{\partial J^\SO_i}{\partial b}=-T(R)\,\Omega_b,
\]
since $\partial(1/d)/\partial p=-1/(\xi p^2)$, $\partial(-1/(a+e))/\partial p=\xi(1-b)/(a+e)^2$ and
$\partial(1/(1-c))/\partial p=-\xi(1-b)/(1-c)^2$, and similarly in $b$.
Since $\partial p/\partial\alpha=-\theta(R)\varrho_{i\nd}\,p/(1-\alpha)^2$, the chain rule gives the formula.
Since $\lambda_i$ is increasing, $b=g_i(\alpha,R)\le g_i(1,R)=a$, so $(1-c)-(a+e)=\xi(b-a)\le0$; hence
$1-c\le a+e$ and $\Omega_p\ge1/(\xi p^2)$. For the bound on $\Omega_b$, $a+e\ge\xi p(1-b)$ gives
$\xi^2p^2/(a+e)^2\le1/(1-b)^2\le1/(1-a)^2$, and $1-c\ge(1-\xi)a+\xi p$ gives
$\xi^2p(1-p)/(1-c)^2\le\xi^2p/((1-\xi)a+\xi p)^2$. Since $\partial g_i/\partial\alpha\ge0$,
\[
\begin{aligned}
\frac{\partial J^\SO_i}{\partial\alpha}\ge{}&\frac{T(R)}{\xi p(1-\alpha)^2}\Big[\theta(R)\varrho_{i\nd}
-(1-\alpha)^2\frac{\partial g_i}{\partial\alpha}\\
&\times\Big(\frac1{(1-a)^2}+\frac{\xi^2p}{((1-\xi)a+\xi p)^2}\Big)\Big],
\end{aligned}
\]
which is nonnegative under~\eqref{eq:floorpt}. Then $J^\SO_i$ is nondecreasing on $\cA$, and $\epsilon_\alpha$
minimizes it. Finally, \eqref{eq:floor} implies \eqref{eq:floorpt}: on $\cA$, $(1-\alpha)^2\le(1-\epsilon_\alpha)^2$,
$\partial g_i/\partial\alpha\le\bar g_i'$, and $\xi^2p/((1-\xi)a+\xi p)^2\le\xi/(4(1-\xi)a)$, the maximum over
$p\ge0$ being attained at $\xi p=(1-\xi)a$. \hfill$\square$

\section{Proofs of the Hold-Up Results}
\label{app:holdup}
In this appendix, $\chi$ and $\chi'$ denote positive constants local to each proof.

\emph{Proof of Lemma~\ref{lem:renewal}.} Node $i$'s deliveries split time into cycles. A delivered sample is
sent at least one slot after its acquisition, so $\delta_i$ starts each cycle at~2 or more and grows by one
per slot: its sum over a cycle of $X$ slots is at least $2X+X(X-1)/2$. Over any initial run of cycles, the
Cauchy--Schwarz inequality gives a time
average of $\delta_i$ of at least $3/2+\bar X/2$, with $\bar X$ the run's mean cycle length. By ergodicity
(Theorem~\ref{thm:exact}(b)), as the run grows, $\bar X\to1/n_i$ and the time average tends to
$\mathbb E\,\delta_i$, almost surely. Hence
$J_i=T(R)(\mathbb E\,\delta_i+1/2)\ge T(R)(2+1/(2n_i))$. \hfill$\square$

\emph{Proof of Lemma~\ref{lem:rare}.} With a blocked direct link and $\varphi_4=0$, a rescue occurs only
in a slot in which the relay is polled (probability $\mu$), is in $s_3$, selects forwarding
(probability $\varphi$), and is decoded (probability $\bar p_{1\nd}(\alpha_3^\fwd,R)$). Hence the rescue
rate is $n_1=\varphi\,\mu\,\bar p_{1\nd}(\alpha^\fwd_3,R)\Pr\{s_3\}$.

\emph{(a) $\Pr\{s_3\}\to\pi_0$ uniformly.} Couple the relay's own buffer with a source-only copy driven by
the same polls and the same uniform draws for acquisitions and decodings. If the two agree at the start of a
slot in which the relay does not forward, they agree at its end, so they can split only in forwarding slots,
which have frequency at most $\mu\varphi$. Once split, with probability at least
$b_{\min}=g_1(\epsilon_\alpha,R_{\max})>0$ both acquire in the next slot and agree again. Hence they disagree a
fraction of time at most $\mu\varphi/b_{\min}$, and $|\Pr\{\Br\text{ empty}\}-\pi_0|\le\mu\varphi/b_{\min}$. The cache empties only at a
rescue (rate $\le\mu\varphi$). It refills within two slots (source idle and acquiring, then polled and
overheard) with probability at least $\epsilon_\mu^2g_\ns(1,R_{\max})\bar p_{\ns1}(\alpha_\ns,R_{\max})>0$, so its
mean refill time is bounded, and $\Pr\{\Bc\text{ empty}\}=O(\varphi)$. Since
$\Pr\{s_3\}\ge\Pr\{\Br\text{ empty}\}-\Pr\{\Bc\text{ empty}\}$, we get $n_1/\varphi\to\kappa(\vz)$ uniformly.

\emph{(b) AoI.} Rescues form a stationary ergodic point process (Theorem~\ref{thm:exact}(b)). Let $X$ be the
interval between consecutive rescues and $H$ the age of the rescued packet under its Palm distribution, so
$\mathbb E[X]=1/n_1$ and, by the Palm inversion formula,
$\bar\delta_\ns=\mathbb E[\sum_{k<X}(H+1+k)]/\mathbb E[X]=1+\mathbb E[XH]/\mathbb E[X]+\mathbb E[X(X-1)]/(2\mathbb E[X])$.
In any two slots, with probability at least $\chi=\epsilon_\mu^2g_\ns(1,R_{\max})\bar p_{\ns1}(\alpha_\ns,R_{\max})$
whatever the past, the source acquires and is then overheard, so the cached packet's age $H_k$ at a slot start
exceeds $h$ with probability at most $(1-\chi)^{\lfloor h/2\rfloor}$. Given the past, a rescue in slot $k$ has
probability at most $\mu\varphi\bar p_{1\nd}$, so the Palm law obeys
$\Pr^0\{H>h\}\le\mu\varphi\bar p_{1\nd}\Pr\{H_k>h\}/n_1=\Pr\{H_k>h\}/\Pr\{s_3\}$. As $\Pr\{s_3\}\to\pi_0>0$, $H$
has geometric tails uniformly in small $\varphi$, $\mathbb E[H^2]$ is bounded, and by Cauchy--Schwarz $\varphi\,\mathbb E[XH]/\mathbb E[X]\le\varphi\,(\mathbb E[X^2]\mathbb E[H^2])^{1/2}/\mathbb E[X]\to0$
once $\mathbb E[X^2]=O(\mathbb E[X]^2)$, shown next. A rescue is a transition of the finite mode chain that
occurs with probability $O(\varphi)$ per slot, while the chain mixes in $O(1)$ slots; by the exponential
limit for passage times to rare events of finite Markov chains \cite{keilson1979markov}, $n_1X$ converges in
distribution to an exponential of mean one. The regeneration path of Theorem~\ref{thm:exact}(b) contains one
rescue, so $\Pr\{X>h\}\le(1-\chi'\varphi)^{\lfloor h/k_0\rfloor}$ for some $\chi'>0$; hence $(n_1X)^2$ is uniformly
integrable, $n_1\mathbb E[X^2]/(2\mathbb E[X])\to1$, and $\varphi\bar\delta_\ns\to\varphi/n_1\to1/\kappa$. 

The relay's own AoI converges by the same coupling, because
its own-process law differs from the source-only law only in forwarding slots and its age has
geometric tails. All bounds depend on $\vz$ only through probabilities that are bounded away from zero
on the compact set $\cZ$, so the convergence is uniform. \hfill$\square$

\emph{Proof of Theorem~\ref{thm:holdup}.} (1) By Lemma~\ref{lem:rare}, $\varphi W(\vz,\vx(\varphi))\to
w_\ns T(R)/\kappa(\vz)$ uniformly on $\cZ$, because $J_1$ is bounded on $\cZ$. The limit is continuous with
a unique minimizer $\vz^\circ$. For every neighborhood $\mathcal O$ of $\vz^\circ$ there is $\chi>0$ with
$\inf_{\cZ\setminus\mathcal O}T/\kappa\ge T(R^\circ)/\kappa(\vz^\circ)+2\chi$, and uniform convergence excludes
minimizers outside $\mathcal O$ for small $\varphi$. Since $\kappa$ increases in $\mu$, the
$\mu$-component of $\vz^\circ$ is $1-\epsilon_\mu$. (2) By Lemma~\ref{lem:renewal} with $n_\ns\le\mu\varphi\le\varphi$,
$\hJ_\ns\ge T(R_{\max})/(2\varphi)\to\infty$. (3) $J_1(\cdot,\vx(\varphi))\to J_1^\SO(\mu,R,\alpha^\own)$ uniformly
(Lemma~\ref{lem:rare}), the limit is continuous in $\vz$, and $\vz^\star\to\vz^\circ$. Finally, by items~1
and~3, for small $\varphi$ every selection gives $\mu^\star>\mu^\dagger$ and $\hJ_1<J^\dagger_1$, and $\vx(\varphi)$
forwards less than $\vx^\dagger$ ($\varphi<\varphi^\dagger_3$, $0\le\varphi^\dagger_4$). \hfill$\square$

\emph{Proof of Proposition~\ref{prop:throttle}.} Let $\cX'$ be the set of profiles with the family's source split
and $\varphi_3\ge\varphi'$, which is compact and contains $\vx(\varphi')$ and $\cX_0$.
On $\cZ\times\cX'$, Assumption~\ref{ass:reach} holds uniformly through the relay path. Since
$\sup_{\vz,\alpha}\bar p_{\ns\nd}\le\exp[-\theta(R_{\min})\varrho_{\ns\nd}]\to0$, Theorem~\ref{thm:exact}(e)
gives $J_i\to J_i^\infty$ uniformly on $\cZ\times\cX'$. Let $\mathcal G=\{(\vx,\vz):\vx\in\cX_0,\ \vz\in\cZ^\star_\infty(\vx)\}$. For every $\chi>0$ there is
$\overline\varrho$ such that, for $\varrho_{\ns\nd}\ge\overline\varrho$, (i) every minimizer of $W(\cdot,\vx(\varphi'))$
lies within $\chi$ of $\cZ^\star_\infty(\vx(\varphi'))$, and (ii) for every $\vx\in\cX_0$ and every minimizer $\vz$ of
$W(\cdot,\vx)$, the pair $(\vx,\vz)$ lies within $\chi$ of $\mathcal G$. Otherwise, as $\varrho_{\ns\nd}\to\infty$, a
sequence of minimizers violating (i) or (ii) has a limit point $(\vx,\vz)$, and by uniform convergence and the
continuity of $W^\infty$, $\vz$ minimizes $W^\infty(\cdot,\vx)$; so $\vz\in\cZ^\star_\infty(\vx(\varphi'))$ in case (i),
and $(\vx,\vz)\in\mathcal G$ in case (ii), since $\cX_0$ is compact: a contradiction. By uniform convergence of $J_1$
and uniform continuity of $J^\infty_1$, for $\varrho_{\ns\nd}$ large every selection satisfies
$\hJ_1(\vx(\varphi'))\le\max_{\cZ^\star_\infty(\vx(\varphi'))}J_1^\infty+\gamma/3$ and, for every $\vx\in\cX_0$,
$\hJ_1(\vx)\ge J_1^\infty(\vz',\vx')-\gamma/3$ for some $(\vx',\vz')\in\mathcal G$, so
$\hJ_1(\vx)\ge\inf_{\vx'\in\cX_0}\min_{\cZ^\star_\infty(\vx')}J_1^\infty-\gamma/3$. The margin hypothesis then gives
$\hJ_1(\vx(\varphi'))\le\hJ_1(\vx)-\gamma/3$. \hfill$\square$

\section{Source-Only Operation}
\label{app:weak}
\emph{Proof of Lemma~\ref{lem:weak}.} Under source-only operation the sink ignores forwards, which
changes only the outcome map of the chain; the direct path of Assumption~\ref{ass:reach} uses no forward, so
Theorem~\ref{thm:exact} and Lemma~\ref{lem:renewal} hold there as stated.
In~\eqref{eq:so},
$1-c=a+e-\xi(a-b)\le a+e$ because $b\le a$, so the last two terms satisfy $1/(1-c)-1/(a+e)\ge0$.
Hence $J^\SO_i\ge T(R)[\frac12+\frac1a+\frac1d]$. In particular,
$T(R)\exp[\theta(R)\varrho_{\ns\nd}/(1-\epsilon_\alpha)]/\xi\le C_\ns(\xi,R)$; conversely, at
$\alpha=\epsilon_\alpha$, $1/(1-c)\le1/((1-\xi)a)$ gives $C_\ns(\xi,R)\le T(R)\exp[\theta(R)\varrho_{\ns\nd}/(1-\epsilon_\alpha)]/\xi+O(1)$ on $\cZ$,
while the relay's term is bounded on $\cZ$. Moving $\mu_1$ or $R$ away from $(\epsilon_\mu,R_{\min})$ raises the SO
objective by an amount that diverges with $\varrho_{\ns\nd}$, so the SO minimizers converge to
$(\epsilon_\mu,R_{\min})$, and so does $\vz_P$; hence $V^\SO_1\to\overline C_1$. Under source-only operation the
relay's own deliveries need a poll and a decoded own transmission, so under every relay policy their rate is
$n_1\le\mu_1\max_{\alpha\in\cA}\bar p_{1\nd}(\alpha,R)$, which tends to $\bar n_1$ at $\vz_P$. Lemma~\ref{lem:renewal}
gives $J_1\ge T(R)(2+1/(2n_1))$ for every relay policy, so $\liminf V^P_1\ge\underline C_1$. \hfill$\square$

\emph{Proof of Corollary~\ref{cor:weak}.} Since $(\vz_0,\overline\vx)$ is feasible,
$W^\dagger\le W(\vz_0,\overline\vx)\to W^\infty(\vz_0,\overline\vx)\le\overline W$, by Theorem~\ref{thm:exact}(e) and
$\bar p_{\ns\nd}\to0$ uniformly. AoIs are nonnegative, so $J^\dagger_1\le W^\dagger/w_1\le\overline W/w_1+o(1)$ and
$J^\dagger_\ns\le\overline W/w_\ns+o(1)$. By Lemma~\ref{lem:weak}, $V^P_\ns=V^\SO_\ns\to\infty$ and
$\liminf V^P_1\ge\underline C_1$. Hence $V^P_1-J^\dagger_1\ge\underline\gamma-o(1)>0$ and
$J^\dagger_\ns<V^P_\ns$ eventually, so item~2 of Theorem~\ref{thm:impl} applies, and item~3 too, since
$V^\SO_i\ge V^P_i$. \hfill$\square$

\emph{$V^P_j$ can be smaller than $V^\SO_j$.} Under source-only operation with a blocked link, relay~$j$'s
cache is always full, so it is in $s_3$ or $s_4$ whenever polled. Proposition~\ref{prop:so} extends to its
policy with the same proof: with $\xi=\mu_j$, $a=g_j(1,R)$, $b=g_j(\alpha^\own_j,R)$ and
$p=\bar p_{j\nd}(\alpha^\own_j,R)$,
\[
J_j=T(R)\Big[\frac12+\frac1{a_1}+\frac1d-\frac1{a_1+e}+\frac1{1-c}\Big],
\]
where $a_1=(1-\xi)a+\xi[\varphi_{j,3}g_j(\alpha^\fwd_{j,3},R)+(1-\varphi_{j,3})a]$ is the acquisition
probability with an empty buffer, $d=\xi(1-\varphi_{j,4})p$, $e=(1-b)d$, and
$c=(1-\xi)(1-a)+\xi\varphi_{j,4}[1-g_j(\alpha^\fwd_{j,4},R)]+\xi(1-\varphi_{j,4})(1-p)(1-b)$. Forwarding in $s_3$
never helps: $a_1$ decreases in $\varphi_{j,3}$, since $g_j(\alpha^\fwd_{j,3},R)<a$, and $J_j$ decreases in $a_1$,
since $e>0$. Forwarding in $s_4$ can help, because it skips the own transmission and senses with sensing power share
$\alpha^\fwd_{j,4}$. For example, take $\xi=0.95$, $T(R)=0.1$\,s, $\theta(R)\varrho_{j\nd}=2$, and
$\lambda_j(\alpha)=0.05+40\alpha^3$\,s$^{-1}$, so that sensing while transmitting at the floor rarely succeeds
($b=0.007$) and decoding at the floor succeeds with probability $0.11$. The best non-forwarding policy
($\alpha^\own_j=\epsilon_\alpha$) gives $J_j=\NvpcSo$\,s, while $\varphi_{j,4}=\NvpcPhi$ with
$\alpha^\fwd_{j,4}=\NvpcAf$ gives $\NvpcFw$\,s, $\NvpcGain\%$ lower; a slot-level simulation gives $\NvpcMcSo$ and
$\NvpcMcFw$\,s. These parameters are chosen to show the effect; in all $\NvpN$
cases of the paper, $V^P_j=V^\SO_j$.

\section{Proof of Proposition~\ref{prop:market}}
\label{app:market}
(1) The set $\cZ\times\cX_1$ is compact.
On it, Assumption~\ref{ass:reach} holds through relay~$j$, whatever relay~$1$ does, with
probabilities bounded away from zero: the polling shares are at least $\epsilon_\mu$, the acquisition
probabilities lie in a compact subset of $(0,1)$, every success probability is at least
$\exp[-\theta(R_{\max})\varrho_{\max}/\epsilon_\alpha]$, where $\varrho_{\max}$ is the largest finite
severity, and $\varphi_{j,3}>0$ is fixed. Theorem~\ref{thm:exact}(b) and (e) give finiteness and
continuity on $\cZ\times\cX_1$. (2) $W$ is continuous on $\cZ\times\cX_1$, so $W^\star(\vx_1)=\min_{\vz\in\cZ}W(\vz,\vx)$
is continuous by Berge's maximum theorem and attains its maximum on the compact set $\cX_1$. Since all
AoIs are positive, $w_\ns\hJ_\ns(\vx)\le W(\vz^\star(\vx),\vx)=W^\star(\vx_1)$. (3) By Berge's theorem the
minimizer correspondence is upper hemicontinuous, so a single-valued minimizer $\vz^\star(\vx_1)$ is
continuous. Then $\hJ_1=J_1(\vz^\star(\vx_1),\vx)$ is continuous on the compact set $\cX_1$ and attains its
minimum. \hfill$\square$

\section*{Acknowledgment}
The system model and the problem formulation are solely the author's. Per IEEE policy, the author
discloses the use of Claude (Anthropic), an AI system, to verify the correctness of the proofs (Sections~\ref{sec:analysis}--\ref{sec:multi}
and the appendices) and help revise them where it found gaps, to assist with the
simulation code and the numerical evaluation, and to improve the quality of the writing. The author checked all
AI-assisted content and is responsible for it.

\bibliographystyle{IEEEtran}
\bibliography{refs}

\begin{thebibliography}{10}
\providecommand{\url}[1]{#1}
\csname url@samestyle\endcsname
\providecommand{\newblock}{\relax}
\providecommand{\bibinfo}[2]{#2}
\providecommand{\BIBentrySTDinterwordspacing}{\spaceskip=0pt\relax}
\providecommand{\BIBentryALTinterwordstretchfactor}{4}
\providecommand{\BIBentryALTinterwordspacing}{\spaceskip=\fontdimen2\font plus
\BIBentryALTinterwordstretchfactor\fontdimen3\font minus
  \fontdimen4\font\relax}
\providecommand{\BIBforeignlanguage}[2]{{%
\expandafter\ifx\csname l@#1\endcsname\relax
\typeout{** WARNING: IEEEtran.bst: No hyphenation pattern has been}%
\typeout{** loaded for the language `#1'. Using the pattern for}%
\typeout{** the default language instead.}%
\else
\language=\csname l@#1\endcsname
\fi
#2}}
\providecommand{\BIBdecl}{\relax}
\BIBdecl

\bibitem{kaul2012realtime}
S.~Kaul, R.~Yates, and M.~Gruteser, ``Real-time status: How often should one
  update?'' in \emph{Proc. IEEE INFOCOM}, 2012, pp. 2731--2735.

\bibitem{aoi_survey}
R.~D. Yates, Y.~Sun, D.~R.~B. III, S.~K. Kaul, E.~Modiano, and S.~Ulukus, ``Age
  of information: An introduction and survey,'' \emph{IEEE J. Sel. Areas
  Commun.}, vol.~39, no.~5, pp. 1183--1210, 2021.

\bibitem{gu2021twohop}
Y.~Gu, Q.~Wang, H.~Chen, Y.~Li, and B.~Vucetic, ``Optimizing information
  freshness in two-hop status update systems under a resource constraint,''
  \emph{IEEE J. Sel. Areas Commun.}, vol.~39, no.~5, pp. 1380--1392, 2021.

\bibitem{pan2023relay}
H.~Pan, J.~Feng, T.-T. Chan, V.~C.~M. Leung, and J.~Li, ``Timely status update
  in relay-assisted cooperative communications,'' \emph{IEEE Trans. Veh.
  Technol.}, vol.~72, no.~12, pp. 15\,745--15\,761, 2023.

\bibitem{wprcn2021aoi}
Y.~Zheng, J.~Hu, and K.~Yang, ``Average age of information in wireless powered
  relay aided communication network,'' \emph{IEEE Internet Things J.}, vol.~9,
  no.~13, pp. 11\,311--11\,323, 2022.

\bibitem{vaezi2023aloha}
K.~Vaezi, N.~Akar, and E.~Kara{\c s}an, ``Modeling age of information in a
  cooperative slotted {Aloha} network,'' \emph{Wireless Netw.}, vol.~29, no.~5,
  pp. 2405--2417, 2023.

\bibitem{tripathi2023multihop}
V.~Tripathi, R.~Talak, and E.~Modiano, ``Information freshness in multihop
  wireless networks,'' \emph{IEEE/ACM Trans. Netw.}, vol.~31, no.~2, pp.
  784--799, 2023.

\bibitem{hart1988incomplete}
O.~Hart and J.~Moore, ``Incomplete contracts and renegotiation,''
  \emph{Econometrica}, vol.~56, no.~4, pp. 755--785, 1988.

\bibitem{kadota2018scheduling}
I.~Kadota, A.~Sinha, E.~Uysal-Biyikoglu, R.~Singh, and E.~Modiano, ``Scheduling
  policies for minimizing age of information in broadcast wireless networks,''
  \emph{IEEE/ACM Trans. Netw.}, vol.~26, no.~6, pp. 2637--2650, 2018.

\bibitem{talak2020optimizing}
R.~Talak, S.~Karaman, and E.~Modiano, ``Optimizing information freshness in
  wireless networks under general interference constraints,'' \emph{IEEE/ACM
  Trans. Netw.}, vol.~28, no.~1, pp. 15--28, 2020.

\bibitem{chiariotti2024strategic}
F.~Chiariotti and L.~Badia, ``Strategic age of information aware interaction
  over a relay channel,'' \emph{IEEE Trans. Commun.}, vol.~72, no.~1, pp.
  101--116, 2024.

\bibitem{badia2021game}
L.~Badia and A.~Munari, ``A game theoretic approach to age of information in
  modern random access systems,'' in \emph{Proc. IEEE GLOBECOM Workshops},
  2021, pp. 1--6.

\bibitem{catania2025cooperative}
D.~E. C.~R. Catania, A.~Buratto, and G.~Perin, ``Static and repeated
  cooperative games for the optimization of the {AoI} in {IoT} networks,'' in
  \emph{Proc. Mediterranean Commun. Comput. Netw. Conf. (MedComNet)}, 2025, pp.
  1--6.

\bibitem{canzian2013stackelberg}
L.~Canzian, L.~Badia, and M.~Zorzi, ``Promoting cooperation in wireless relay
  networks through {Stackelberg} dynamic scheduling,'' \emph{IEEE Trans.
  Commun.}, vol.~61, no.~2, pp. 700--711, 2013.

\bibitem{liu2014contract}
Y.~Liu, X.~Zhong, Y.~Yan, J.~Wang, and W.~Saad, ``Incentives in cooperative
  networks: A contract-theoretic perspective,'' \emph{EURASIP J. Wireless
  Commun. Netw.}, vol. 2014, p. 211, 2014.

\bibitem{xiao2023crowdsensing}
M.~Xiao, Y.~Xu, J.~Zhou, J.~Wu, S.~Zhang, and J.~Zheng, ``{AoI}-aware incentive
  mechanism for mobile crowdsensing using {Stackelberg} game,'' in \emph{Proc.
  IEEE INFOCOM}, 2023, pp. 1--10.

\bibitem{luan2021entropy}
N.~Luan, K.~Xiong, Z.~Zhang, H.~Zheng, Y.~Zhang, P.~Fan, and G.~Qu, ``Age-aware
  utility maximization in relay-assisted wireless powered communication
  networks,'' \emph{Entropy}, vol.~23, no.~9, p. 1177, 2021.

\bibitem{zhang2021pricing}
M.~Zhang, A.~Arafa, J.~Huang, and H.~V. Poor, ``Pricing fresh data,''
  \emph{IEEE J. Sel. Areas Commun.}, vol.~39, no.~5, pp. 1211--1225, 2021.

\bibitem{hao2020regulating}
S.~Hao and L.~Duan, ``Regulating competition in age of information under
  network externalities,'' \emph{IEEE J. Sel. Areas Commun.}, vol.~38, no.~4,
  pp. 697--710, 2020.

\bibitem{keilson1979markov}
J.~Keilson, \emph{Markov Chain Models---Rarity and Exponentiality}, ser.
  Applied Mathematical Sciences.\hskip 1em plus 0.5em minus 0.4em\relax New
  York: Springer, 1979, vol.~28.

\end{thebibliography}

\end{document}